\let\originalbibliographystyle\bibliographystyle
\renewcommand{\bibliographystyle}[1]{\originalbibliographystyle{bst/#1}}
\documentclass[pdflatex,sn-nature]{sn-jnl}
\let\bibliographystyle\originalbibliographystyle

\usepackage{graphicx}
\usepackage{amsmath,amssymb,amsfonts}
\usepackage{booktabs}
\usepackage{longtable}
\makeatletter
\newcommand{\FloatBarrier}{\par\begingroup\let\@elt\relax
  \edef\@tempa{\@botlist\@deferlist\@dbldeferlist}%
  \ifx\@tempa\@empty\else\clearpage\fi\endgroup}
\makeatother

\makeatletter
\DeclareRobustCommand{\panellabel}[2]{%
  \begingroup
  \phantomsection
  \edef\@currentlabel{\thefigure#1}%
  \label{#2}%
  \def\@currentlabel{#1}%
  \label{sub@#2}%
  \endgroup
}

\def\LT@makecaption#1#2#3{\LT@mcol\LT@cols l{\hbox to\z@{\parbox[t]\LTcapwidth{\tablecaptionfont\raggedright#1{#2\hskip2mm}#3\vphantom{y}\par\vskip\belowcaptionskip}\hss}}}
\makeatother

\begin{document}

\title[Short title]{A generalisable foundation model of human electrophysiology with a shared cortical representation}

\author[1,2]{\fnm{Qinfan} \sur{Xiao}}

\author[2]{\fnm{Zheqi} \sur{Yuan}}

\author[1,2]{\fnm{Jimin} \sur{Zhuang}}

\author[2]{\fnm{Zhonghao} \sur{Zhai}}

\author[1]{\fnm{Chao} \sur{Zhang}}

\author[1]{\fnm{Wen} \sur{Wu}}

\author[5]{\fnm{Yifu} \sur{Cao}}

\author[5]{\fnm{Ming} \sur{Ding}}

\author[1]{\fnm{Xing} \sur{Xie}}

\author[1,2]{\fnm{Bowen} \sur{Zhou}}

\author[4]{\fnm{Yuanning} \sur{Li}}

\author[3]{\fnm{Andrew} \sur{Thwaites}}

\author*[1,2,3]{\fnm{Chao} \sur{Zhang}}\email{cz277@tsinghua.edu.cn}

\affil[1]{\orgname{Shanghai Artificial Intelligence Laboratory}, \orgaddress{\country{China}}}

\affil[2]{\orgdiv{Department of Electronic Engineering}, \orgname{Tsinghua University}, \orgaddress{\country{China}}}

\affil[3]{\orgdiv{Department of Human Communication Sciences}, \orgname{University College London}, \orgaddress{\country{UK}}}

\affil[4]{\orgdiv{School of Biomedical Engineering}, \orgname{ShanghaiTech University}, \orgaddress{\city{Shanghai}, \country{China}}}

\affil[5]{\orgdiv{School of Instrumentation Science and Opto-electronics Engineering}, \orgname{Beihang University}, \orgaddress{\city{Beijing}, \country{China}}}

\abstract{
Electroencephalography (EEG), magnetoencephalography (MEG) and intracranial electroencephalography (iEEG) provide different projections of the same underlying cortical activity. Limited data and scarce annotations constrain modelling within any single recording system, while aligning recordings across systems traditionally requires biophysical source models built from costly individual anatomy. These obstacles hinder generalisable representation learning across diverse subjects, devices and modalities. Here we introduce BrainOmni2, a self-supervised foundation model pretrained on over 35,000 hours of EEG, MEG and iEEG recordings from 33,611 participants. Without anatomy or forward models, BrainOmni2 learns a shared latent representation consistent with known cortical organisation, supporting generalisation and task knowledge transfer across subjects, devices and modalities. Across diverse decoding tasks, BrainOmni2 matches or outperforms existing specialist and foundation models, retaining its advantage with limited training data or sensor channels. BrainOmni2 could be integrated into existing electrophysiology workflows as a general-purpose foundation for neuroscientific, clinical and brain--computer interface applications.}


\maketitle

\section{Introduction}\label{sec:introduction}

Electroencephalography (EEG), magnetoencephalography (MEG) and intracranial electroencephalography (iEEG) measure different projections of the same cortical activity~\cite{buzsaki2012fields,dubarry2014simultaneous}. Together they provide essential tools for studying human brain function, with applications in cognitive neuroscience, neurological diagnosis and brain--computer interfaces~\cite{parvizi2018ieeg,metzger2023speech}. In principle, their common origin means that data acquired in one recording system should inform the others. In practice, each system occupies its own observation space. Recording systems differ in physical quantities, channel counts and sensor layouts. As a result, it remains challenging for neuroscientific analyses and decoding models to cross device and modality boundaries. Instead, each dataset is typically analysed in its own observation space using a dedicated pipeline and a task-specific model trained on scarce experimental labels. Such fragmentation keeps recordings as isolated resources rather than a collective asset for understanding brain activity.

Foundation models have shifted machine learning from building task-specific models towards pretraining on large corpora and adapting to diverse downstream applications. Pretrained by self-supervision on unlabelled data, they learn generalisable and versatile representations. In language~\cite{brown2020gpt3}, vision~\cite{he2022mae}, protein sequences~\cite{lin2023esm2} and single-cell biology~\cite{theodoris2023geneformer}, they now serve as shared infrastructure. Neural recordings suit this paradigm well, as unlabelled recordings are abundant whereas task labels are costly to obtain. A growing family of brain foundation models has therefore emerged to learn representations from large unlabelled neural corpora~\cite{baselineBrainBERT2023,baselineBrant2023,relatedLaBraM2024,relatedCBraMod2025,relatedCSBrain2025,methodPopulationTransformer2025,baselineBrainOmni2025,baselineREVE2025,baselineMEGXL2026}.

Despite this progress, challenges remain. Recordings from different sensor configurations are conventionally related through biophysical source models, which estimate cortical activity by inverting a forward model of its projection onto the sensors~\cite{baillet2017meg}. Source space provides a principled common frame to study brain activity~\cite{dale2000dynamic}, but individualised models require anatomical imaging and recording-specific operators~\cite{gramfort2013mne}, which are rarely available across large heterogeneous collections. Existing brain foundation models take the opposite approach, scaling to large heterogeneous corpora without biophysical models through channel-independent processing or channel-specific embeddings. Their representations, however, remain tied to sensor-level input rather than anchored to the cortex, and few cover all three modalities. Source modelling thus offers a cortical frame but does not scale, whereas foundation models scale but lack a cortical frame. Whether self-supervised pretraining, without anatomy or forward models, can learn a shared, cortically organised latent space that supports generalisable decoding across subjects, devices and modalities remains open.

Here, we introduce BrainOmni2, a self-supervised foundation model for EEG, MEG and iEEG that treats each recording as a partial observation of a shared latent brain state. Training proceeds in two stages. First, a separate tokenizer learns discrete pretraining targets shared across recording systems by reconstructing sensor signals through two mappings mirroring the inverse and forward problems. In the inverse mapping, an encoder compresses any sensor array, specified only by sensor positions, orientations and sensor types, into a fixed number of latent queries shared across all recordings as analogues of cortical sources. In the forward mapping, a decoder reconstructs the signal at any requested sensor from these latent queries, forcing signals from different recording systems into a shared latent space. BrainOmni2 is then pretrained through masked token prediction to learn generalisable representations by recovering brain dynamics from incomplete observations (Fig.~\ref{fig:study-overview-b}).

We pretrained BrainOmni2 on over 35,000 hours of recordings from 33,611 participants and five sensor types: scalp EEG electrodes, MEG magnetometers, MEG gradiometers, electrocorticography (ECoG) and stereoelectroencephalography (SEEG) electrodes (Fig.~\ref{fig:study-overview-a}). Without access to anatomy during pretraining, BrainOmni2 mapped recordings from different systems into a shared latent space. Within this space, latent queries developed spatially differentiated cortical associations that recurred across subjects, devices and modalities. Finetuned decoders weighted these queries according to task demands, in line with prior neuroscientific knowledge, for example by emphasising visual regions for visual tasks. Joint pretraining on EEG, MEG and iEEG improved decoding in each modality relative to single-modality pretraining, suggesting that each modality benefited from the complementary views of shared cortical activity. Within the shared latent space, task knowledge transferred across subjects, devices and modalities (Fig.~\ref{fig:study-overview-c}). Across diverse decoding applications, from sequence-level to frame-level decoding, BrainOmni2 matched or outperformed existing specialist and foundation models, and its advantage held with reduced training data or channels (Fig.~\ref{fig:study-overview-d}). These results show that BrainOmni2, trained on raw recordings alone, can learn a cortically organised shared latent space for EEG, MEG and iEEG, providing a common foundation for decoding across recordings.

\begin{figure}[!htbp]
\centering
\includegraphics[width=\textwidth,height=0.815\textheight,keepaspectratio]{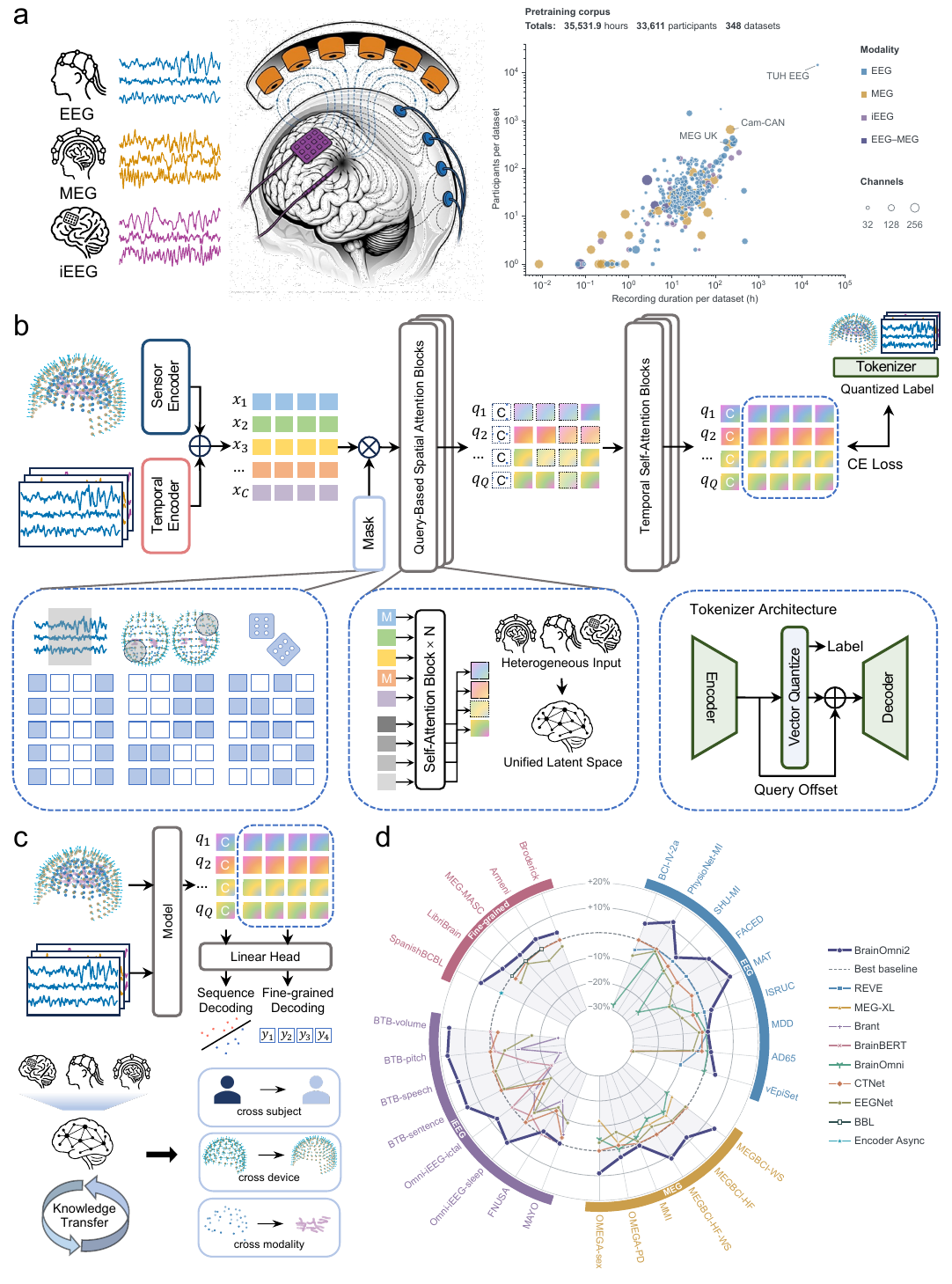}
\caption{\label{fig:study-overview}\textbf{Study overview.}
\panellabel{a}{fig:study-overview-a}\textbf{a}, Pretraining corpus after preprocessing, totalling 35,531.9 hours from 33,611 participants. Each bubble shows one dataset, coloured by its predominant recording type and sized by its median channel count, as detailed in Supplementary Table~S1.
\panellabel{b}{fig:study-overview-b}\textbf{b}, Architecture and pretraining. Query-based spatial attention (QSA) maps heterogeneous sensor configurations into the shared latent space, and temporal attention models temporal structure. The model predicts the discrete targets generated by a separate tokenizer under diverse masking patterns.
\panellabel{c}{fig:study-overview-c}\textbf{c}, BrainOmni2 supports both sequence-level and frame-level decoding applications. Within the shared latent space, it learns from diverse recordings and generalises across subjects, devices and modalities.
\panellabel{d}{fig:study-overview-d}\textbf{d}, Relative percentage difference from the best baseline on each task, marked by the dashed ring, across modalities and temporal scales.
}
\end{figure}

\section{Results}\label{sec:results}

\subsection{A cortically organised shared latent space emerges without biophysical models}\label{sec:results-cortical-latent-space}

We first asked whether the 32 latent queries, which receive no anatomical information during pretraining, nonetheless acquired cortical associations. We analysed nine recording conditions from five datasets spanning naturalistic language comprehension, somatosensory stimulation with finger movement, face perception and verbal working memory paradigms: EEG and MEG from the Kymata~\cite{datasetKymata2026}, Somatomotor~\cite{datasetSomato2025} and Face~\cite{wakeman2015dataset} datasets, MEG from the Armeni dataset~\cite{datasetArmeni2022}, and scalp EEG and iEEG from the VerbalWM dataset~\cite{datasetVerbalWM2023,datasetVerbalWMBoran2020} (Supplementary Section~S5). For each query, we compared its attention over sensors with the sensor weights of minimum-norm inverse operators, used only in this post hoc analysis, yielding its association with each of 68 cortical regions of interest (ROIs) in the Desikan--Killiany atlas (Methods, Section~\ref{sec:cortical-associations}). Inverse operators were constructed from individual MRIs for four datasets and from template anatomy for VerbalWM, with iEEG electrodes placed at their published coordinates. Three randomly initialised models were analysed identically.

Within each condition, we asked how strongly the queries differed in their regional preferences. We removed additive query and ROI effects and measured the root-mean-square (RMS) amplitude of the remaining associations. The pretrained model showed greater spatial selectivity than the matched random initialisations (Fig.~\ref{fig:cortical-associations-c}).

We then asked whether the same query favoured similar regions in different recordings. For each pair of conditions, we correlated the association maps of each query across the 68 ROIs and averaged the correlations over the 32 queries (Fig.~\ref{fig:cortical-associations-b}). Of the 36 pairs, four compared modalities within a dataset, 12 compared datasets within a modality and 20 differed in both dataset and modality. The pretrained maps showed correspondence across datasets and modalities, and the same comparison was repeated for each random initialisation (Extended Data Fig.~\ref{fig:initialisation-cross-dataset}).

To examine reproducibility over time, we compared each window with the opposite half of its recording, holding the inverse operator fixed. To examine reproducibility across subjects, we compared each subject with the others recorded in the same condition. Regional profiles were reproducible within recordings, while agreement across subjects varied across conditions (Fig.~\ref{fig:cortical-associations-d},\ref{sub@fig:cortical-associations-e}). Randomly initialised models also showed reproducible profiles (Extended Data Fig.~\ref{fig:initialisation-reproducibility}).

Given this correspondence, we asked which regional preferences were shared across noninvasive recordings. We averaged recordings within subjects and subjects within each condition. For the Kymata, Somatomotor and Face datasets, the EEG and MEG maps then received equal weight within each dataset. The Armeni dataset contributed its MEG map and the VerbalWM dataset its scalp EEG map. Averaging the five dataset maps with equal weight yielded one cortical profile per query (Fig.~\ref{fig:cortical-associations-a}, Extended Data Fig.~\ref{fig:dataset-association-maps}).

\subsection{Decoding draws on task-relevant cortical associations within the shared latent space}\label{sec:results-task-relevant-associations}

We next asked how trained task heads used queries with different cortical associations to distinguish classes, examining auditory pitch discrimination (the SINGSING dataset~\cite{datasetOpenNeuroDs006629,inbar2025pitch}), face perception (the Face dataset), motor imagery (BCI-IV-2a~\cite{datasetBCIIV2a2012}) and verbal working memory (VerbalWM) (datasets in Supplementary Section~S3, task head training in Supplementary Section~S5). SINGSING, Face and BCI-IV-2a shared one reference association matrix, the equally weighted average of the Kymata, Somatomotor and Armeni dataset maps constructed as in Fig.~\ref{fig:cortical-associations-a}, which placed their task heads on a common spatial basis. The VerbalWM iEEG task head used the associations measured with its intracranial inputs.

For each class, we took the magnitude of each query coefficient after removing the component shared across classes, normalised the 32 query weights to sum to one, and used them to average the association maps of the queries (Methods, Section~\ref{sec:cortical-associations}). The reference association matrix was thus fixed within a task, and the query weights determined which cortical associations were most prominent in each projection.

The projections combined recurring sensory associations with variation between classes (Fig.~\ref{fig:cortical-associations-f}). Pitch classes emphasised right temporal regions, with stronger temporal weighting for the largest deviant. Occipital weighting varied across face classes. In VerbalWM, visual letter encoding showed stronger occipital weighting than memory maintenance. The two hand-imagery classes showed complementary hemispheric weighting within temporal and occipitotemporal associations.

\begin{figure}[!p]
\centering
\includegraphics[width=\linewidth,height=0.645\textheight,keepaspectratio]{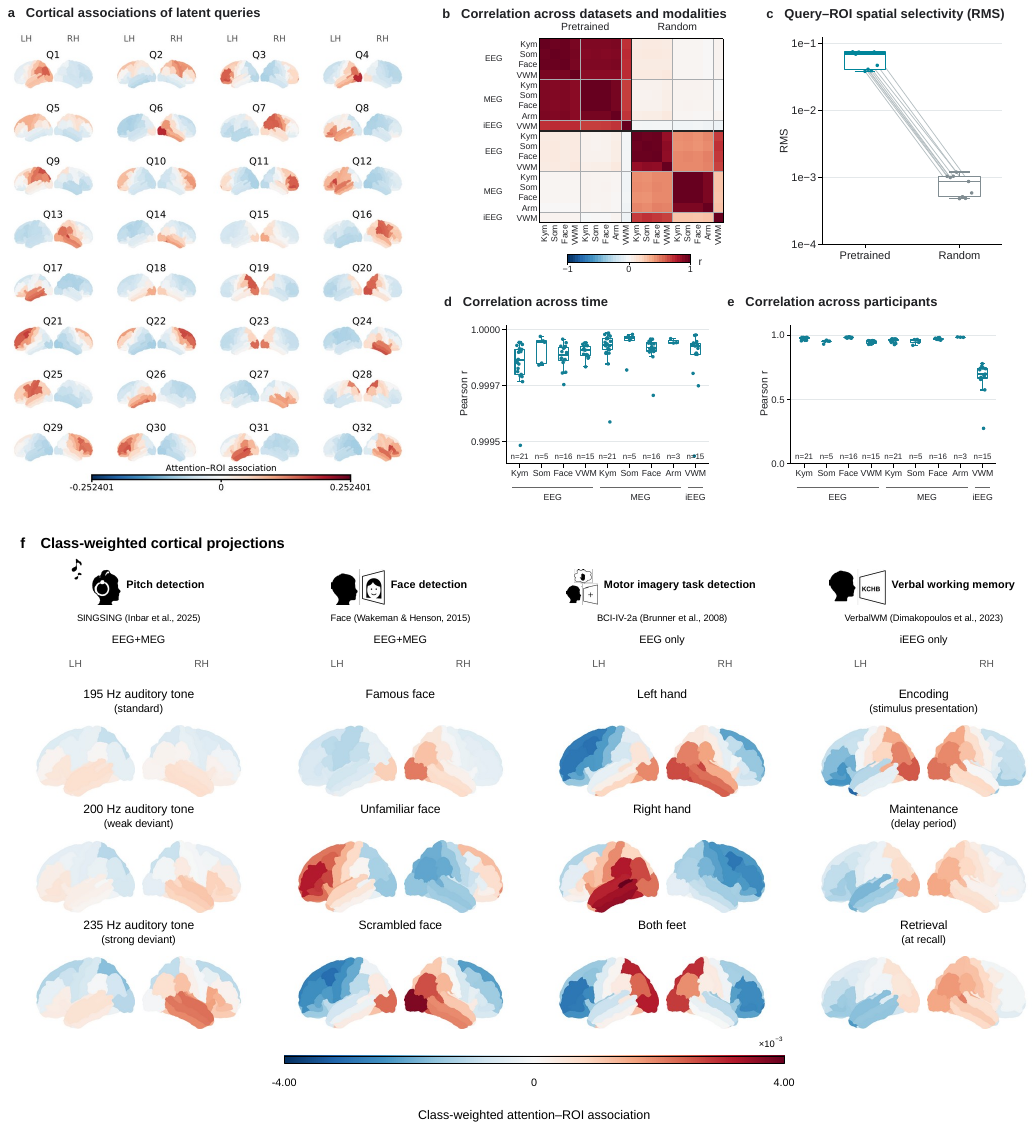}
\caption{\label{fig:cortical-associations}\textbf{Cortical associations of latent queries and their weighting by task heads.}
\panellabel{a}{fig:cortical-associations-a}\textbf{a}, Each dataset contributes one fifth of each query map. EEG and MEG maps are averaged within the Kymata, Somatomotor and Face datasets. Armeni contributes MEG and VerbalWM contributes scalp EEG. LH and RH denote hemispheres.
\panellabel{b}{fig:cortical-associations-b}\textbf{b}, Each cell averages 32 Pearson correlations of the same query across 68 ROIs between the association matrices of two conditions, for nine dataset--modality conditions in the pretrained model and one random initialisation. Axes group EEG, MEG and iEEG, and Kym, Som, Arm and VWM denote Kymata, Somatomotor, Armeni and VerbalWM. The colour scale spans $[-1,1]$.
\panellabel{c}{fig:cortical-associations-c}\textbf{c}, Paired dots show RMS amplitude for the association matrices of the nine conditions, and random values average three initialisations per condition. The ordinate is logarithmic.
\panellabel{d}{fig:cortical-associations-d}\textbf{d}, Each dot averages pretrained correlations between each window and the opposite half of its recording over queries, windows and recordings within one subject (expanded ordinate).
\panellabel{e}{fig:cortical-associations-e}\textbf{e}, Each dot averages correlations of the same query between one subject and the other subjects in its condition. In \textbf{c--e}, boxes show medians and interquartile ranges, whiskers extend to the most extreme values within 1.5 interquartile ranges, with all values overlaid.
\panellabel{f}{fig:cortical-associations-f}\textbf{f}, For each of 12 selected classes, the map combines cortical query associations according to the normalised magnitude of the task head coefficients for that class. SINGSING, Face and BCI-IV-2a use a common reference association matrix formed by equally weighting the Kymata, Somatomotor and Armeni dataset maps, whereas VerbalWM uses its iEEG association matrix. All views share one scale, and red/blue indicate relatively stronger/weaker weighted query--ROI associations.
Cortical association analyses are summarised descriptively across subjects, conditions and random initialisations, without significance tests.}
\end{figure}

Finally, we tested whether queries with greater weight contributed more to prediction. With each trained task head fixed, we ranked queries by coefficient magnitude across classes and removed the feature blocks of either the 16 highest-weight or 16 randomly selected queries. Removing the highest-weight queries reduced balanced accuracy more than random removal in all three tasks. The respective losses were 15.0 and 1.5 percentage points for SINGSING, 10.2 and 5.4 for Face, and 14.6 and 10.7 for BCI-IV-2a (Extended Data Fig.~\ref{fig:query-removal} and Supplementary Table~S6). Thus, the weights also identified the query features on which predictions depended most.

\subsection{Complementary aspects of shared cortical activity benefit each modality}\label{sec:results-joint-pretraining}

Having established a cortically organised shared latent space, we next asked what this space offered for decoding. EEG, MEG and iEEG originate from the same cortical activity, yet their distinct observation spaces have kept them apart, and most brain foundation models are pretrained on only one or two modalities. It therefore remains unclear whether combining all three modalities benefits each or dilutes features important to it. We tested this by comparing joint pretraining with single-modality pretraining.

We constructed a benchmark of 23 unimodal sequence-level decoding tasks, comprising 9 EEG, 6 MEG and 8 iEEG tasks, each predicting one label per input segment. These tasks spanned motor imagery, emotion recognition, sleep staging, clinical diagnosis, demographic attributes, cognitive states and auditory responses (Methods, Section~\ref{sec:downstream-datasets}). For each modality, we compared the joint model with a single-modality model of matched architecture, training pipeline and number of updates, including a retrained tokenizer. We evaluated balanced accuracy using frozen-backbone probing, which trains only the task head and thus tests the pretrained representation without backbone adaptation (Methods, Section~\ref{sec:downstream-evaluation}).

Joint pretraining increased fold-averaged balanced accuracy, which weights all task--fold units equally, in all three modalities, for EEG (joint: 0.6037, single-modality: 0.5741, $P=0.00228$), MEG (joint: 0.6253, single-modality: 0.5994, $P=3.50\times10^{-5}$) and iEEG (joint: 0.7219, single-modality: 0.7079, $P=0.0115$, Fig.~\ref{fig:joint-pretraining-a}). Mean balanced accuracy was higher after joint pretraining on 6 of 9 EEG tasks, all 6 MEG tasks and 7 of 8 iEEG tasks, suggesting that joint pretraining learned representations that better support decoding.

However, the joint corpus contained more recording hours than any single-modality corpus, comprising 91.8\% EEG, 3.5\% MEG, 4.1\% iEEG and 0.6\% synchronous EEG--MEG (Methods, Section~\ref{sec:pretraining-corpus}), so data volume could also have contributed to these gains. To examine this, we pretrained models on 3\%, 10\%, 25\%, 50\%, 75\% and 100\% of the joint corpus. With training updates held fixed, frozen-backbone probing balanced accuracy showed a modest upward trend across corpus fractions for EEG and MEG and no clear trend for iEEG (Fig.~\ref{fig:joint-pretraining-b}). The fraction closest in duration to each single-modality corpus was the full joint corpus for EEG and 3\% of the joint corpus for MEG and iEEG. At this fraction, joint pretraining still exceeded single-modality pretraining in all three modalities, for EEG (joint: 0.6037, single-modality: 0.5741, $P=0.00228$), MEG (joint: 0.6147, single-modality: 0.5994, $P=4.84\times10^{-6}$) and iEEG (joint: 0.7233, single-modality: 0.7079, $P=0.00367$). These results suggest that the advantage of joint pretraining did not arise from additional recording hours alone, but rather from exposure to complementary views of shared cortical activity within the shared latent space.

\begin{figure}[!tp]
\centering
\includegraphics[width=\textwidth,height=0.817\textheight,keepaspectratio]{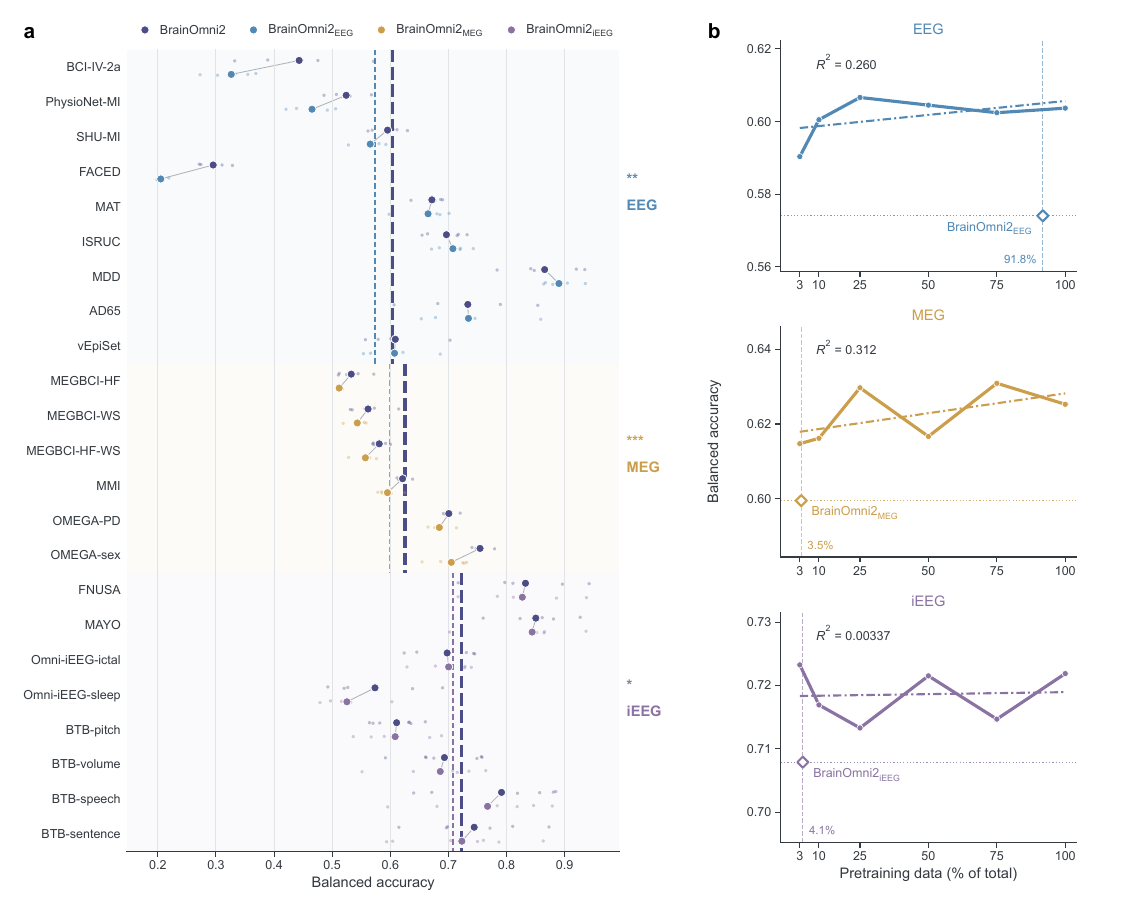}
\caption{\label{fig:joint-pretraining}\textbf{Joint pretraining on EEG, MEG and iEEG benefits each modality.}
\panellabel{a}{fig:joint-pretraining-a}\textbf{a}, Frozen-backbone probing on 23 unimodal tasks after joint or single-modality pretraining. Large points show task means, small points show paired seed-averaged fold scores and dashed lines show fold-averaged balanced accuracy. *$P<0.05$, **$P<0.01$, ***$P<0.001$.
\panellabel{b}{fig:joint-pretraining-b}\textbf{b}, Fold-averaged balanced accuracy of frozen-backbone probing on the 23 unimodal tasks for models pretrained on different fractions of the joint corpus. Solid lines show joint pretraining, dash-dotted lines show linear fits annotated with $R^2$, and open diamonds show single-modality pretraining, placed at the fraction of the joint corpus with comparable recording hours.
Fold-averaged balanced accuracy weights all seed-averaged fold scores equally across tasks (EEG: $n=45$, MEG: $n=30$, iEEG: $n=48$). $P$ values are from two-sided paired $t$-tests across folds with Holm correction across the three modalities, applied separately to the full-corpus comparisons in \textbf{a} and the duration-matched comparisons in \textbf{b}.
}
\end{figure}

\subsection{Task knowledge transfers across subjects, devices and modalities}\label{sec:results-task-transfer}

\begin{figure}[!tp]
\centering
\includegraphics[width=\textwidth,height=0.816\textheight,keepaspectratio]{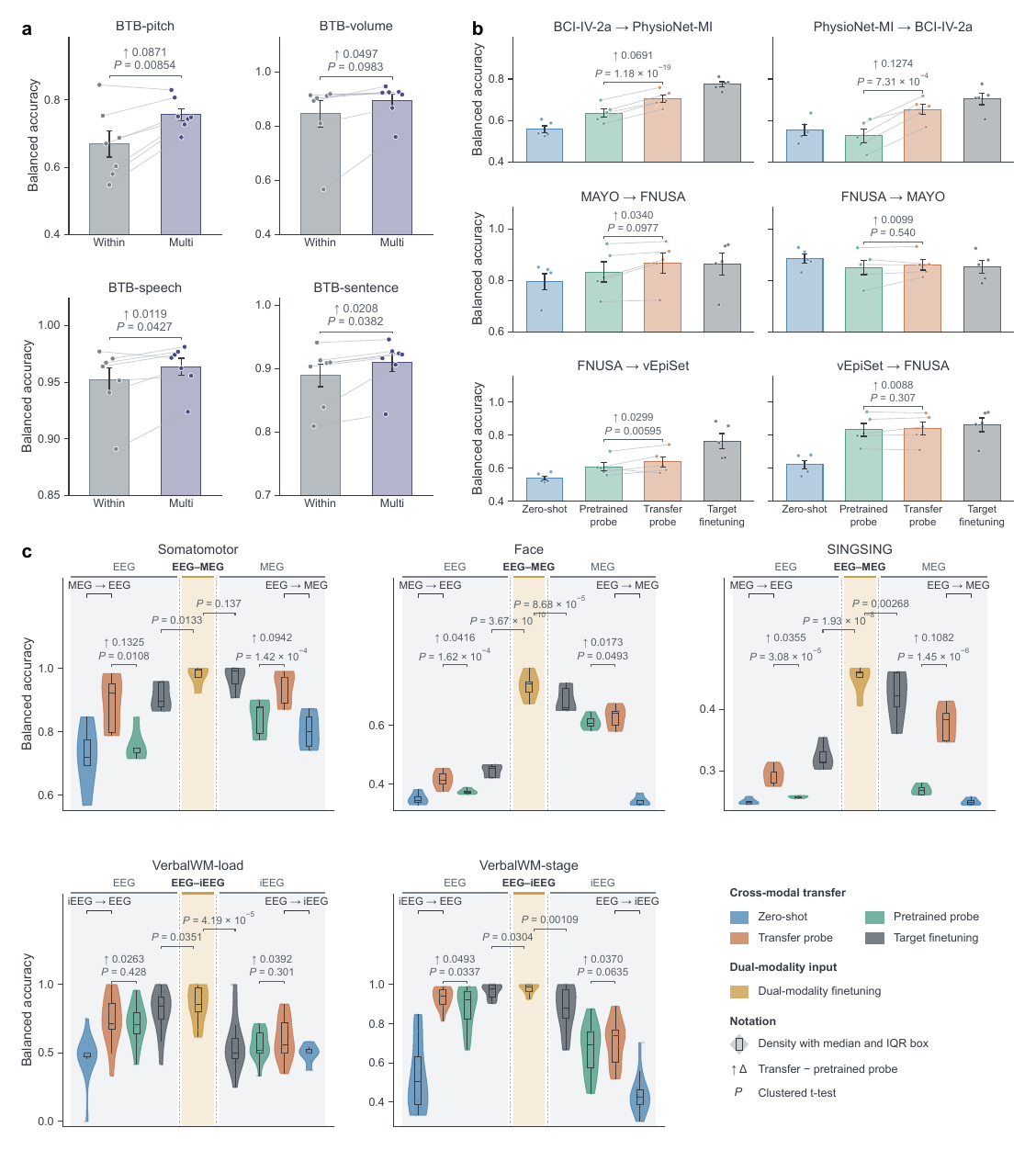}
\caption{\label{fig:transfer}\textbf{Task knowledge transfers across subjects, devices and modalities.}
\panellabel{a}{fig:transfer-a}\textbf{a}, Multi-subject and within-subject finetuning, labelled Multi and Within, on four BrainTreebank tasks.
\panellabel{b}{fig:transfer-b}\textbf{b}, Transfer between independent datasets: zero-shot decoding, pretrained probe, transfer probe and full target finetuning.
\panellabel{c}{fig:transfer-c}\textbf{c}, Transfer between synchronous EEG--MEG and EEG--iEEG recordings, showing the conditions in \textbf{b} alongside dual-modality finetuning. Upper brackets compare dual-modality finetuning with finetuning on either modality alone.
Points in \textbf{a,b} and violins in \textbf{c} show seed-averaged fold scores ($n=7$ in \textbf{a}, $n=5$ in \textbf{b} and EEG--MEG tasks in \textbf{c}, and $n=15$ in VerbalWM tasks). Bars in \textbf{a,b} show mean $\pm$ s.e.m., and boxes in \textbf{c} mark the median and interquartile range. Arrows give mean differences where shown, and $P$ values are from uncorrected two-sided cluster-robust paired $t$-tests clustered by subject.
}
\end{figure}

The cortical associations of latent queries recurred across subjects and corresponded across modalities (Section~\ref{sec:results-cortical-latent-space}), suggesting that the shared latent space could provide a common frame for different recordings. We therefore tested whether task knowledge could be reused across recordings within this space in three settings: multi-subject finetuning across iEEG subjects with different implantations, transfer between independent datasets differing in subjects and devices, and transfer between synchronously recorded modalities from the same subjects (Fig.~\ref{fig:transfer}).

We first examined transfer across subjects. In multichannel iEEG, electrode number and placement vary widely across individuals, so decoding has often been trained and tested separately for each subject. We evaluated the four BrainTreebank~\cite{datasetBrainTreebank2024} tasks of sentence onset, speech detection, pitch and volume from seven subjects with 91--205 electrodes at varying implantation sites. Under per-subject splits, we asked whether multi-subject finetuning, in which one model is trained on all subjects within the shared latent space, improved decoding relative to within-subject finetuning (Methods, Section~\ref{sec:downstream-evaluation}, Fig.~\ref{fig:transfer-a}). Multi-subject finetuning increased mean balanced accuracy on all four tasks, most strongly on pitch (multi-subject: 0.7564, within-subject: 0.6693, $P=0.00854$), as well as on sentence onset ($P=0.0382$), speech detection ($P=0.0427$) and volume ($P=0.0983$). Pooling across subjects thus improved decoding even though electrode positions did not correspond across implantations.

Beyond subjects within a single dataset, we next tested bidirectional transfer between three pairs of independently acquired datasets that differed in both subjects and devices (Fig.~\ref{fig:transfer-b}). The EEG datasets BCI-IV-2a and PhysioNet-MI~\cite{datasetPhysioNet2000,datasetPhysioNetMI2009} both contained motor imagery of the left hand, right hand and feet. The other two pairs distinguished epileptiform from physiological activity, one between the iEEG datasets MAYO and FNUSA~\cite{datasetFNUSAMayo2020} and one between FNUSA and the EEG dataset vEpiSet~\cite{datasetVEpiSet2025}. We evaluated two transfer settings. Zero-shot decoding applied the model finetuned on the source dataset directly to the target dataset without target training. To isolate backbone transfer, we compared frozen-backbone probing on the target dataset using the backbone finetuned on the source dataset, termed the transfer probe, with the pretrained backbone, termed the pretrained probe. Zero-shot decoding exceeded chance in all six directions, for example from BCI-IV-2a to PhysioNet-MI (zero-shot: 0.5584, chance: 0.3333), and decoding from FNUSA to MAYO even exceeded full finetuning on MAYO (zero-shot: 0.8848, target finetuning: 0.8521, chance: 0.5000). The transfer probe achieved higher mean balanced accuracy than the pretrained probe in all six directions. The largest gains occurred from PhysioNet-MI to BCI-IV-2a (transfer probe: 0.6538, pretrained probe: 0.5264, $P=7.31\times10^{-4}$) and in the reverse direction (transfer probe: 0.7053, pretrained probe: 0.6362, $P=1.18\times10^{-19}$). Source-task representations thus improved decoding on independent datasets from other subjects and devices.

We then tested transfer with synchronous recordings, which observe the same neural activity on the same trials and thus vary the modality while holding subjects fixed. We evaluated both transfer directions across five multimodal sequence-level decoding tasks: Somatomotor, Face and SINGSING with EEG--MEG, and VerbalWM-load and VerbalWM-stage with EEG--iEEG (Fig.~\ref{fig:transfer-c}). Zero-shot decoding exceeded chance in both directions on Somatomotor (MEG to EEG: 0.7207, EEG to MEG: 0.8029, chance: 0.5000) and VerbalWM-stage (iEEG to EEG: 0.5282, EEG to iEEG: 0.4364, chance: 0.3333), but remained near chance in both directions on Face (chance: 0.3333), SINGSING (chance: 0.2500) and VerbalWM-load (chance: 0.5000). Nevertheless, the transfer probe achieved higher mean balanced accuracy than the pretrained probe in all ten directions. The largest gains occurred from MEG to EEG on Somatomotor (transfer probe: 0.8879, pretrained probe: 0.7554, $P=0.0108$) and from EEG to MEG on SINGSING (transfer probe: 0.3770, pretrained probe: 0.2688, $P=1.45\times10^{-6}$). Source finetuning thus likely adapted the backbone to task-relevant features shared by both modalities, even when zero-shot decoding performed poorly.

Beyond cross-modal transfer, the shared latent space also allows task knowledge to be combined across synchronous recordings. We therefore finetuned on both modalities together as a single input, termed dual-modality finetuning, and compared this with finetuning on either modality alone (Methods, Section~\ref{sec:downstream-evaluation}, Fig.~\ref{fig:transfer-c}). Dual-modality finetuning increased mean balanced accuracy in all ten paired comparisons across the five multimodal tasks, for example on Face (EEG--MEG: 0.7348, MEG: 0.6876, $P=8.68\times10^{-5}$) and VerbalWM-load (EEG--iEEG: 0.8558, EEG: 0.7967, $P=0.0351$). Although additional input channels may have contributed to these gains, task knowledge could be both transferred and combined across modalities even when task heads were not directly interchangeable. Together, these experiments indicate that task knowledge can be reused across subjects, devices and modalities within the shared latent space.

\subsection{BrainOmni2 matches or outperforms existing models across EEG, MEG and iEEG decoding}\label{sec:results-decoding-benchmarks}

We finally tested the practical value of BrainOmni2 across sequence-level and frame-level decoding. On the 23 unimodal sequence-level decoding tasks, we compared BrainOmni2 with existing specialist and foundation models (Supplementary Section~S4), evaluating foundation models under both full finetuning and frozen-backbone probing. We also tested whether the advantage of BrainOmni2 held with reduced training data or channels, and extended the comparison to frame-level decoding, which predicts one label per output frame, in auditory and typing tasks.

\textbf{Unimodal sequence-level decoding.} Under full finetuning, BrainOmni2 had the highest mean balanced accuracy on 22 of the 23 tasks. On EEG, BrainOmni2 ranked highest on all nine tasks (Fig.~\ref{fig:sequence-level-decoding-a}), exceeding REVE~\cite{baselineREVE2025} by a relative 12.70\% on motor imagery in PhysioNet-MI (BrainOmni2: 0.6908, REVE: 0.6130, $P=8.94\times10^{-26}$) and by 11.41\% on emotion recognition in FACED~\cite{datasetFACED2023} (BrainOmni2: 0.6113, REVE: 0.5487, $P=1.49\times10^{-18}$). On MEG, it ranked highest on all six tasks (Fig.~\ref{fig:sequence-level-decoding-b}), exceeding BrainOmni~\cite{baselineBrainOmni2025} by a relative 14.33\% on sex classification in OMEGA-sex~\cite{datasetOMEGA2016} (BrainOmni2: 0.8705, BrainOmni: 0.7614, $P=7.05\times10^{-28}$) and MEG-XL~\cite{baselineMEGXL2026} by 17.09\% on motor and cognitive imagery in MEGBCI-HF-WS~\cite{datasetMEGBCI2021} (BrainOmni2: 0.6623, MEG-XL: 0.5656, $P=3.30\times10^{-6}$). On iEEG, it ranked highest on seven of eight tasks (Fig.~\ref{fig:sequence-level-decoding-c}), falling slightly below BrainBERT~\cite{baselineBrainBERT2023} only on the single-channel FNUSA task (BrainOmni2: 0.8631, BrainBERT: 0.8757, $P=0.535$). In BrainTreebank, it exceeded BrainBERT by a relative 33.74\% on speech detection (BrainOmni2: 0.9518, BrainBERT: 0.7117, $P=0.00610$) and by 48.60\% on sentence onset (BrainOmni2: 0.8893, BrainBERT: 0.5984, $P=9.02\times10^{-4}$).

\begin{figure}[!tp]
\centering
\includegraphics[width=\textwidth,height=0.765\textheight,keepaspectratio]{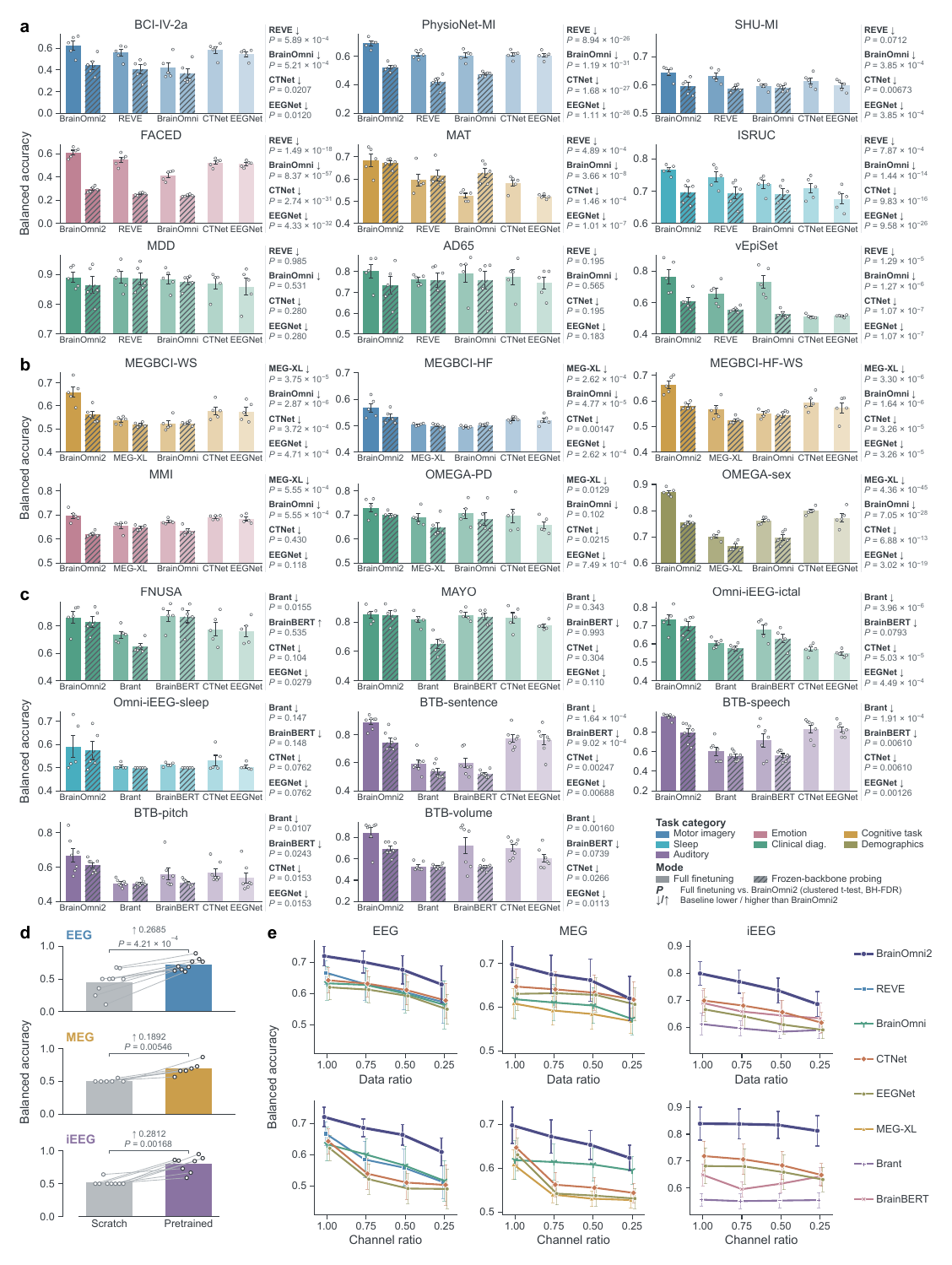}
\caption{\label{fig:sequence-level-decoding}\textbf{Unimodal sequence-level decoding benchmark.}
\panellabel{a}{fig:sequence-level-decoding-a}\panellabel{b}{fig:sequence-level-decoding-b}\panellabel{c}{fig:sequence-level-decoding-c}\textbf{a--c}, Balanced accuracy on 9 EEG (\textbf{a}), 6 MEG (\textbf{b}) and 8 iEEG (\textbf{c}) tasks under full finetuning, shown as solid bars, and frozen-backbone probing, shown as hatched bars. Bars show mean $\pm$ s.e.m. over seed-averaged fold scores ($n=5$, or $n=7$ for BrainTreebank). $P$ values compare BrainOmni2 under full finetuning with each baseline using two-sided cluster-robust paired $t$-tests clustered by subject, Benjamini--Hochberg corrected across the four baselines per task. Arrows mark lower ($\downarrow$) or higher ($\uparrow$) baseline means.
\panellabel{d}{fig:sequence-level-decoding-d}\textbf{d}, Comparison between pretrained BrainOmni2 and BrainOmni2 trained from scratch. Small points show task means, lines connect the same task, and arrows and values give mean differences. $P$ values are from two-sided paired $t$-tests across task means ($n=9$ EEG, $6$ MEG and $8$ iEEG) with Holm correction across the three modalities.
\panellabel{e}{fig:sequence-level-decoding-e}\textbf{e}, Decoding with reduced training data or channels. Each is reduced to 75\%, 50\% and 25\% while the other is retained at full size, and iEEG channel reduction uses the four multichannel BrainTreebank tasks.
Bars in \textbf{d} and points in \textbf{e}, showing mean $\pm$ s.e.m., report task-averaged balanced accuracy across equally weighted tasks.
}
\end{figure}

Under frozen-backbone probing, shown as hatched bars in Fig.~\ref{fig:sequence-level-decoding-a}--\ref{sub@fig:sequence-level-decoding-c}, BrainOmni2 had higher mean balanced accuracy than the strongest foundation model on 19 of the 23 tasks, but remained lower than under full finetuning on every task. It also fell below the best specialist model, CTNet~\cite{baselineCTNet2024} or EEGNet~\cite{baselineEEGNet2018}, on 14 of the 23 tasks. This suggests that pretraining yields generalisable representations, although strong decoding still benefits from adapting the backbone, possibly because the diversity and difficulty of brain decoding tasks limit what a frozen representation can capture.

To separate the contribution of pretraining from that of the architecture, we trained the same architecture from scratch on each downstream task. Balanced accuracy remained close to chance on most of the 23 tasks (Fig.~\ref{fig:sequence-level-decoding-d}). Pretraining increased task-averaged balanced accuracy for EEG (pretrained: 0.7201, scratch: 0.4516, $P=4.21\times10^{-4}$), MEG (pretrained: 0.6977, scratch: 0.5085, $P=0.00546$) and iEEG (pretrained: 0.7990, scratch: 0.5178, $P=0.00168$). The advantage of BrainOmni2 therefore depends on pretraining rather than on the architecture alone.

\begin{figure}[!tp]
\centering
\includegraphics[width=\textwidth,height=0.851\textheight,keepaspectratio]{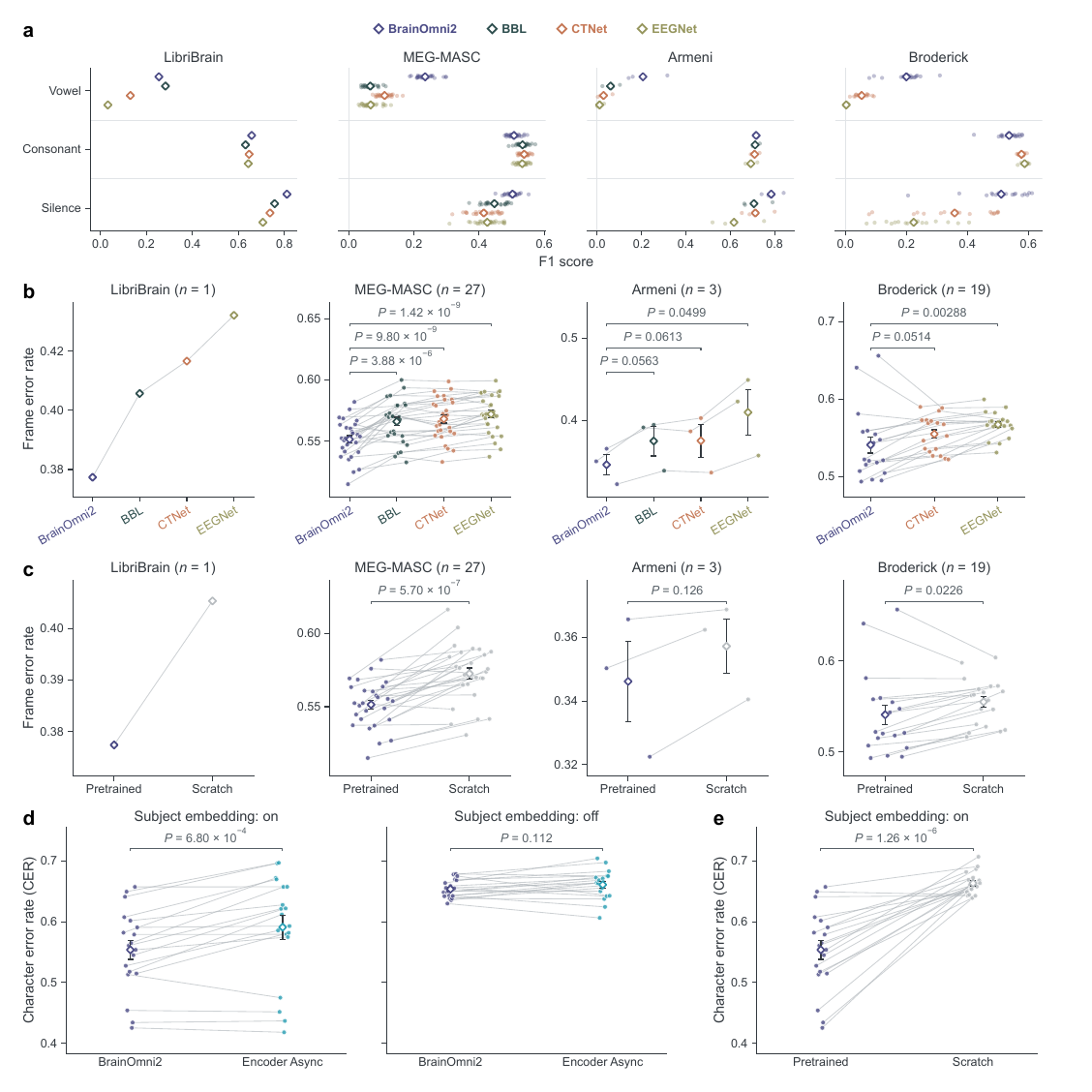}
\caption{\label{fig:fine-grained-decoding}\textbf{Frame-level decoding benchmark.}
\panellabel{a}{fig:fine-grained-decoding-a}\textbf{a}, Auditory decoding F1 scores for vowel, consonant and silence.
\panellabel{b}{fig:fine-grained-decoding-b}\textbf{b}, Auditory decoding frame error rates of BrainOmni2, CTNet, EEGNet and, on MEG datasets, BBL.
\panellabel{c}{fig:fine-grained-decoding-c}\textbf{c}, Frame error rates of pretrained BrainOmni2 and BrainOmni2 trained from scratch.
\panellabel{d}{fig:fine-grained-decoding-d}\textbf{d}, Typing decoding character error rate (CER) of BrainOmni2 and Encoder Async, the CTC encoder of Brain2Qwerty v2, with and without subject embeddings.
\panellabel{e}{fig:fine-grained-decoding-e}\textbf{e}, CER of pretrained BrainOmni2 and BrainOmni2 trained from scratch with subject embeddings.
Small points show subjects ($n=1$, 27, 3 and 19 for LibriBrain, MEG-MASC, Armeni and Broderick, and $n=19$ for SpanishBCBL), lines connect paired subjects and diamonds show means, with s.e.m. error bars in \textbf{b--e} where $n>1$. $P$ values are from uncorrected two-sided paired $t$-tests across subjects.
}
\end{figure}

Labelled brain recordings are difficult to collect and recording hardware is costly, so downstream training data and sensors are often limited. We therefore repeated the benchmarks with 75\%, 50\% and 25\% of the downstream training data or channels (Methods, Section~\ref{sec:downstream-evaluation}, Fig.~\ref{fig:sequence-level-decoding-e}). BrainOmni2 had the highest task-averaged balanced accuracy at every fraction. Compared with the strongest baseline trained on all data and all channels, BrainOmni2 remained higher using as little as 50\% of the training data for EEG (BrainOmni2: 0.6763, REVE: 0.6670), MEG (BrainOmni2: 0.6617, CTNet: 0.6470) and iEEG (BrainOmni2: 0.7359, CTNet: 0.6984). Under channel reduction, it likewise remained higher with 75\% of the channels for EEG (BrainOmni2: 0.6854, REVE: 0.6670), 50\% for MEG (BrainOmni2: 0.6531, CTNet: 0.6470) and 25\% for iEEG (BrainOmni2: 0.8125, CTNet: 0.7187). These results suggest that the generalisable representations learned by BrainOmni2 pretraining could lower the requirements for labelled data and recording hardware.

\textbf{Frame-level decoding.} Because many decoding applications require temporally resolved predictions rather than one label per sequence, we next evaluated BrainOmni2 on frame-level decoding (Methods, Section~\ref{sec:downstream-evaluation}). In auditory decoding, each 125 ms frame of continuous speech listening was classified as vowel, consonant or silence across four datasets: LibriBrain~\cite{datasetLibriBrain2025}, MEG-MASC~\cite{datasetMEGMASC2023}, Armeni and Broderick~\cite{datasetBroderick2018}. Compared with CTNet, EEGNet and, on the MEG datasets, BBL~\cite{baselineBBL2025}, BrainOmni2 achieved the lowest mean frame error rate on all four datasets (Fig.~\ref{fig:fine-grained-decoding-b}), along with the highest F1 score for silence on all four and for vowels on three (Fig.~\ref{fig:fine-grained-decoding-a}). In typing decoding on SpanishBCBL~\cite{datasetSpanishBCBL2026}, we decoded typed characters using connectionist temporal classification (CTC) and compared BrainOmni2 with Encoder Async, the CTC encoder of Brain2Qwerty v2~\cite{baselineBrain2QwertyV2_2026}. Without subject embeddings, mean character error rate (CER) did not differ significantly (BrainOmni2: 0.6537, Encoder Async: 0.6609, $P=0.112$), underscoring the difficulty of the task. With subject embeddings, BrainOmni2 had a mean CER 0.0373 lower than Encoder Async (BrainOmni2: 0.5536, Encoder Async: 0.5909, $P=6.80\times10^{-4}$, Fig.~\ref{fig:fine-grained-decoding-d}). Relative to training from scratch, pretraining reduced mean frame error rate on all four auditory datasets, for example on MEG-MASC (pretrained: 0.5515, scratch: 0.5727, $P=5.70\times10^{-7}$, Fig.~\ref{fig:fine-grained-decoding-c}), and lowered mean CER in typing decoding (pretrained: 0.5536, scratch: 0.6634, $P=1.26\times10^{-6}$, Fig.~\ref{fig:fine-grained-decoding-e}), indicating that pretraining also benefits frame-level decoding.

Overall, BrainOmni2 matched or outperformed existing specialist and foundation models across EEG, MEG and iEEG in both sequence-level and frame-level decoding, even with reduced training data or channels.

\FloatBarrier
\section{Discussion}\label{sec:discussion}

BrainOmni2 learns a shared latent space for EEG, MEG and iEEG from sensor signals and sensor geometry alone, without anatomy or forward models. Its latent queries acquired spatially selective cortical and hemispheric associations that recurred across datasets and modalities and were reproducible across time and subjects. Randomly initialised models also gave reproducible profiles, but pretraining substantially increased spatial selectivity. This indicates that pretraining shapes which regions each query favours, whereas profile reproducibility partly reflects architectural and anatomical constraints. One interpretation is that reconstructing every modality from the same queries acts like combined EEG--MEG source imaging, in which modalities with distinct sensitivity profiles jointly constrain the underlying sources better than either alone~\cite{sharon2007,henson2009}. Unlike source imaging, BrainOmni2 obtains this organisation without individual anatomy, making it applicable to large collections of recordings without MRI.

These associations provide a reference frame for interpreting model representations, not source estimates. They were inferred from sensor attention and inverse-operator weights at the resolution of 68 regions, and the task maps additionally depend on the coefficients of trained task heads. Within these limits, task heads weighted queries largely in line with known functional anatomy, emphasising right temporal regions for pitch and occipital regions for visual letter encoding.

The shared latent space also benefited learning. Joint pretraining on EEG, MEG and iEEG improved decoding in each modality relative to single-modality pretraining, showing that combining distinct observation spaces enriched rather than diluted the features important to each. In frozen-backbone probing, this advantage persisted at approximately matched recording durations, consistent with the complementary views described above rather than additional recording hours alone. 
A concurrent study spanning electrophysiological and haemodynamic recordings reported similar benefits of joint pretraining for MEG and iEEG decoding \cite{banville2026universal}.
Task knowledge was also reusable within this space. Multi-subject finetuning on BrainTreebank improved decoding, although electrode positions did not correspond across subjects, offering an alternative to training separate decoders for each iEEG subject. Moreover, transfer probes outperformed pretrained probes between independently acquired datasets and between synchronously recorded modalities, and dual-modality finetuning further improved decoding. Task knowledge can thus be both transferred and combined across subjects, devices and modalities.

BrainOmni2 matched or outperformed existing specialist and foundation models across EEG, MEG and iEEG in both sequence-level and frame-level decoding. Training the same architecture from scratch performed far worse, confirming that this advantage derives from pretraining. A single pretrained model can be adapted to new datasets with any sensor configuration, without anatomical imaging or a dedicated architecture. Its advantage persisted with reduced training data or channels, which matters most where labelled recordings are costly and sensor coverage is constrained, as in clinical monitoring and portable brain--computer interfaces. BrainOmni2 could therefore lower the data and hardware requirements of new decoding applications and serve as a common starting point across electrophysiology workflows.

This study has several limitations that point to directions for future work. Although we assembled the pretraining corpus from diverse sources, EEG accounted for 91.8\% of the recording hours, reflecting the greater availability of public EEG data. Pretraining with larger MEG and iEEG collections would reveal how modality composition shapes the shared latent space and decoding in each modality. Decoding performance increased only modestly as the joint corpus was enlarged. This may reflect strong heterogeneity across recordings, or indicate that further gains from scale require more effective objectives and model architectures. Frozen-backbone probing remained below full finetuning on every task. Versatile representations that serve diverse decoding tasks without adaptation remain an open challenge for brain foundation models~\cite{relatedEEGFMCompass2026,relatedEEGFMWorth2026}. Promising directions include lightweight adaptation methods and pretraining objectives that yield more broadly applicable representations.

Together, these results show that self-supervised pretraining across EEG, MEG and iEEG learns a cortically organised shared latent space without anatomy or forward models, supporting decoding and transfer across subjects, devices and modalities. Requiring only sensor signals and sensor geometry, BrainOmni2 could be integrated into existing electrophysiology workflows as a common foundation for neuroscientific, clinical and brain--computer interface applications, allowing previously isolated recordings to inform one another.

\FloatBarrier
\section{Online Methods}\label{sec:methods}
\subsection{Pretraining corpus}\label{sec:pretraining-corpus}
We assembled a diverse pretraining corpus spanning subjects, devices, modalities and tasks, primarily from publicly available datasets including OpenNeuro~\cite{datasetOpenNeuro2021}, TUH EEG~\cite{datasetTUH2016}, Cam-CAN~\cite{datasetCamCAN2017}, the Kymata collection~\cite{datasetKymata2026} and the MEG UK Database (\url{https://meguk.ac.uk/database/}), together with one private optically pumped magnetometer (OPM) MEG dataset acquired in house. Supplementary Table~S1 lists each dataset with its modality, participants, recording duration and channel count after preprocessing. The pretraining corpus included recordings from Face and SINGSING without their task labels. All other downstream evaluation datasets were disjoint from the pretraining corpus.

After preprocessing, the corpus comprised 348 datasets, 33,611 participants and 35,531.9 h of recordings, with channel counts spanning 1--428. By modality, EEG contributed 32,620.3 h, MEG 1,251.5 h and iEEG 1,460.8 h, while a further 199.2 h comprised synchronous EEG--MEG recordings.

\subsection{Data preprocessing}\label{sec:data-preprocessing}
Despite standards such as the Brain Imaging Data Structure (BIDS)~\cite{Gorgolewski2016BIDS} and its extensions to EEG, MEG and iEEG~\cite{Pernet2019EEGBIDS,Niso2018MEGBIDS,Holdgraf2019iEEGBIDS}, converting heterogeneous recordings across devices and modalities into a uniform pretraining format at scale remains challenging. We standardised waveforms and metadata describing sensor geometry and sensor type across EEG, MEG and iEEG datasets.

Channel preprocessing retained EEG, MEG magnetometer and gradiometer, ECoG and SEEG channels. During pretraining, we also excluded channels marked bad in the source metadata. Where EEG datasets lacked sensor locations, we corrected channel names and mapped matched names to standard international 10--20 positions. Only iEEG datasets with electrode locations were included in pretraining. Each retained sensor was represented by its three-dimensional position in metres, its orientation and its sensor type. MEG orientations came from sensor metadata, while EEG and iEEG orientations were set to zero vectors.

Waveform preprocessing standardised sampling rates and signal scales. We applied notch filters at 50 and 60\,Hz and a 0.5--85\,Hz bandpass filter, lowering the upper cutoff to one-third of the native sampling rate for recordings sampled below 256\,Hz. Recordings were then resampled to 256\,Hz, and EEG was referenced to the channel average. Pretraining used 30\,s segments. Within each segment, every channel was standardised using its own mean and standard deviation.

Brain recordings can contain low-quality segments caused by external artefacts, sensor faults or poor electrode contact. To screen for such segments, we computed the maximum absolute value of each segment under session-level z-score normalisation. Segments with values below 1 or above 30 were flagged and randomly sampled at 10\% per epoch during pretraining to limit their influence. Additionally, we discarded the first 60\,s of each TUH EEG recording, where signal quality tended to be lower.

\subsection{Model architecture}\label{sec:model-architecture}
The tokenizer and BrainOmni2 receive the same input $\Omega=(X,P,S)$, comprising waveforms $X\in\mathbb{R}^{C\times T}$, sensor positions and orientations $P\in\mathbb{R}^{C\times6}$ and sensor types $S=(s_1,\ldots,s_C)$, where $C$ is the channel count and $T$ the number of temporal samples. In both models, a temporal encoder extracts local waveform features from each channel, a sensor encoder embeds the sensor metadata of each channel, and a query-based spatial attention (QSA) encoder aggregates the resulting sensor tokens into a fixed number of latent queries ($Q=32$). The tokenizer quantises the latent queries into discrete codes and reconstructs sensor waveforms through a QSA decoder. The QSA encoder and decoder operate independently at each temporal position. BrainOmni2 additionally models each latent query sequence over time with temporal attention. The two models use the same encoders but share no parameters. Architecture settings are listed in Supplementary Table~S2.

\textbf{Temporal encoder.} The temporal encoder applies a shared Conv1D layer to each channel waveform, producing $W$ temporal tokens per channel and the feature tensor $Z^{\mathrm{time}}\in\mathbb{R}^{C\times W\times D}$ ($D=512$). A kernel of 36 samples and a stride of 32 samples convert the 256\,Hz input to an 8\,Hz token rate, and adjacent windows overlap by four samples to preserve temporal continuity.

\textbf{Sensor encoder.} Recordings from different devices differ in the number, placement and type of sensors, so a channel carries no fixed meaning across recordings. To interpret each channel, the sensor encoder embeds its position, orientation and sensor type. Let $r_c,o_c\in\mathbb{R}^{3}$ denote the position and orientation of channel $c$. Because position distributions differ across recordings, we centre and scale positions separately within the EEG, MEG and iEEG groups. Here, the MEG group comprises magnetometers and gradiometers, and the iEEG group comprises ECoG and SEEG electrodes. For each group $g$ with $C_g$ channels, we compute
\begin{equation}
\overline{r}_g=\frac{1}{C_g}\sum_{c\in g}r_c,\qquad
R_g=\sqrt{\frac{1}{C_g}\sum_{c\in g}\lVert r_c-\overline{r}_g\rVert_2^2},\qquad
\widetilde{r}_c=\frac{r_c-\overline{r}_g}{R_g}\quad(c\in g).
\end{equation}
Normalised positions are concatenated with unchanged orientations to give $\widetilde{p}_c=\operatorname{concat}(\widetilde{r}_c,o_c)\in\mathbb{R}^{6}$. A spatial MLP maps this descriptor to the embedding dimension, and a type embedding encodes measurement properties, including the physical quantity measured. Because normalisation removes the relative placement of different sensor groups, the type embedding could also capture their typical spatial relationships. We compute the sensor embedding in two steps as
\begin{align}
h_c&=W_2\operatorname{GELU}\!\left(\operatorname{LN}(W_1\widetilde{p}_c)\right)
+\operatorname{Emb}(s_c),\\
e_c&=\operatorname{LN}\!\left(h_c+\operatorname{FFN}(h_c)\right).
\end{align}
Here, $\operatorname{LN}$ denotes layer normalisation, $\operatorname{GELU}$ the Gaussian error linear unit and $\operatorname{FFN}$ a feedforward network. Stacking sensor embeddings gives $E=[e_1,\ldots,e_C]^{\top}\in\mathbb{R}^{C\times D}$. Adding $e_c$ to every temporal token of sensor $c$ gives $Z\in\mathbb{R}^{C\times W\times D}$, which places waveform features in their physical sensor context.

\textbf{Query-based spatial attention encoder.} Although recording systems differ in their sensors, each recording is a partial observation of the same underlying brain activity. Mirroring the inverse problem, the QSA encoder aggregates any available sensor tokens into $Q$ latent queries, yielding a fixed-size shared latent representation regardless of channel count. At each temporal position $w$, we prepend $Q$ learnable initial query vectors $L\in\mathbb{R}^{Q\times D}$ to the $C$ sensor tokens $Z_w\in\mathbb{R}^{C\times D}$:
\begin{equation}
U_w=\operatorname{concat}(L,Z_w)\in\mathbb{R}^{(Q+C)\times D}.
\end{equation}
The concatenated tokens pass through spatial self-attention blocks. To support masked inputs, a visibility vector $m_w\in\{0,1\}^{C}$ marks visible channels as one, and each block applies the attention mask
\begin{equation}
A_w^{\mathrm{enc}}=
\begin{bmatrix}
\mathbf{1}_{Q\times Q} & \mathbf{1}_{Q\times1}m_w^{\top} \\
\mathbf{1}_{C\times Q} & \mathbf{1}_{C\times1}m_w^{\top}
\end{bmatrix},
\end{equation}
where an entry of one permits attention from the row token to the column token. All tokens can attend to every latent query and to visible sensor tokens, so masked channels contribute no information to the latent queries. Retaining the resulting query tokens at all temporal positions yields $Z^{\mathrm{query}}\in\mathbb{R}^{Q\times W\times D}$. Because sensor identity enters only through sensor embeddings rather than channel indices, QSA is equivariant to sensor permutations, and $Z^{\mathrm{query}}$ is invariant to channel order.

\textbf{Vector quantisation with query-specific biases.} The tokenizer applies layer normalisation to the latent queries and maps them to discrete codes in a shared codebook of size $K=4,096$. Because features from different latent queries follow different distributions, direct quantisation can produce uneven codebook use and limit the capacity available to each query. We therefore subtract a learnable bias $\mu\in\mathbb{R}^{Q\times1\times D}$ for each query before assigning the residuals to codes by cosine similarity:
\begin{equation}
\widetilde{Z}^{\mathrm{query}}=\operatorname{Quantize}(Z^{\mathrm{query}}-\mu)+\mu.
\end{equation}
The biases absorb these differences between queries, so the shared codebook represents the remaining variation. As each bias is fixed for its query and independent of the input, it adds no sample-specific information for the decoder. A rotation-based gradient estimator~\cite{methodRotationTrick2025} propagates gradients through the discrete assignments.

\textbf{QSA decoder.} The QSA decoder, mirroring the forward problem, reconstructs sensor tokens at any requested sensor from the quantised latent queries. It uses the same block design as the encoder, except that target sensor embeddings from the sensor encoder replace the input sensor tokens and act as sensor queries. At each temporal position, the $Q$ quantised latent queries are concatenated with the $C$ sensor queries, and each decoder block applies the asymmetric attention mask
\begin{equation}
A^{\mathrm{dec}}=
\begin{bmatrix}
\mathbf{1}_{Q\times Q} & \mathbf{0}_{Q\times C} \\
\mathbf{1}_{C\times Q} & I_C
\end{bmatrix}.
\end{equation}
Latent queries therefore do not attend to sensor queries, and each sensor query attends only to the latent queries and to itself. A transposed convolution with the same kernel size and stride as the temporal encoder maps the decoded sensor tokens back to waveforms $\widehat{X}$.

\textbf{Temporal attention.} BrainOmni2 applies 12 layers of bidirectional temporal attention with rotary positional embeddings~\cite{methodRoPE2021} to the latent query sequences. A query-specific learnable \texttt{[CLS]} token is prepended to each query sequence to summarise global information. The \texttt{[CLS]} output $H_{\mathrm{cls}}\in\mathbb{R}^{Q\times1\times D}$ is used for sequence-level decoding, and the remaining outputs $H_{\mathrm{frame}}\in\mathbb{R}^{Q\times W\times D}$ are used for frame-level decoding. During pretraining, a prediction head consisting of root mean square normalisation (RMSNorm) and a linear layer predicts the tokenizer codes from $H_{\mathrm{frame}}$ (Section~\ref{sec:self-supervised-pretraining}).

\subsection{Self-supervised pretraining}\label{sec:self-supervised-pretraining}

Pretraining proceeds in two stages. The tokenizer is first trained by self-reconstruction to learn discrete codes for brain signals, and BrainOmni2 is then trained to predict these codes from masked input.

\textbf{Tokenizer pretraining.} The tokenizer objective combines reconstruction and quantisation terms. For reconstruction, we first use the mean squared error $\mathcal{L}_{\mathrm{mse}}$ between the input $X$ and reconstruction $\widehat{X}$ to match waveform amplitude. We then add two Pearson correlation losses so that reconstructed waveforms follow the trend of the input: $\mathcal{L}_{\mathrm{frame}}$ within each temporal encoder frame and $\mathcal{L}_{\mathrm{multiframe}}$ over each span of three consecutive frames. For waveform vectors $(u,\widehat{u})$ with Pearson correlation coefficient $\rho$, we define
\begin{align}
\mathcal{L}_{\mathrm{mse}}
&=\frac{1}{CT}\lVert X-\widehat{X}\rVert_F^2,\\
\ell_{\mathrm{pcc}}(u,\widehat{u})
&=\exp\!\left[-\rho(u,\widehat{u})\right]-\exp(-1).
\end{align}

The quantisation objective has three terms: an assignment loss that pulls each token representation and its assigned code together, a balance loss that encourages even codebook use, and a centring loss that keeps the mean code vector near zero. Let $z$ be a normalised projected residual, $v_k$ the normalised vector of code $k$ among $K$ codes, and $v^\star$ the code with the highest cosine similarity to $z$. With $\operatorname{sg}$ the stop-gradient operator, $\overline{p}$ the assignment distribution averaged over tokens, $H$ its entropy and $h_0$ an entropy threshold that avoids excessive penalties, the losses are
\begin{align}
\mathcal{L}_{\mathrm{assign}}
&=\operatorname{MSE}\!\left(v^\star,\operatorname{sg}(z)\right)
+\beta\operatorname{MSE}\!\left(z,\operatorname{sg}(v^\star)\right),\\
\mathcal{L}_{\mathrm{balance}}
&=\max\!\left(0,h_0-\frac{H(\overline{p})}{\log K}\right),\\
\mathcal{L}_{\mathrm{centre}}
&=\left\|K^{-1}\sum_{k=1}^{K}v_k\right\|_2^2.
\end{align}
With $\beta=0.25$, $h_0=0.98$, $\lambda_{\mathrm{balance}}=1$ and $\lambda_{\mathrm{centre}}=0.01$, the quantisation and overall objectives are
\begin{align}
\mathcal{L}_{\mathrm{vq}}
&=\mathcal{L}_{\mathrm{assign}}
+\lambda_{\mathrm{balance}}\mathcal{L}_{\mathrm{balance}}+\lambda_{\mathrm{centre}}\mathcal{L}_{\mathrm{centre}},\\
\mathcal{L}_{\mathrm{tokenizer}}
&=\mathcal{L}_{\mathrm{mse}}+\mathcal{L}_{\mathrm{frame}}
+\mathcal{L}_{\mathrm{multiframe}}+\mathcal{L}_{\mathrm{vq}}.
\end{align}

\textbf{BrainOmni2 pretraining.} The frozen tokenizer encodes the complete input into discrete codes, which BrainOmni2 learns to predict from masked views. Predicting discrete codes rather than waveforms encourages higher-level signal representations with less dependence on noise or artefacts.

To prevent the model from recovering masked signals by interpolating from adjacent channels or time points, we combine temporal, block and random masking (Fig.~\ref{fig:study-overview-b}), together hiding 75\% of channel--time tokens in each sample. Temporal masking hides all channels over contiguous 2 s intervals, covering 25\% of positions, so that the model must infer the missing signals from the preceding and following context. A further 50\% of positions outside these intervals are hidden by block masking with probability 0.75 or by random masking with probability 0.25 for each sample. Block masking hides neighbouring channels over a shared 2 s interval, so that missing signals must be inferred across space and time rather than interpolated from adjacent channels. Random masking hides dispersed channel--time positions, broadening the patterns encountered during training.

We weight the prediction loss at each temporal position by the fraction of masked channels to emphasise inference from incomplete observations. Normalising weights within each sample stabilises the loss scale across masking patterns. For tokenizer targets $y_{bqw}$, predicted logits $\widehat{y}_{bqw}$ over $K$ codes and channel visibility indicators $m_{bcw}$,
\begin{align}
\ell_{bw}
&=\frac{1}{Q}\sum_{q=1}^{Q}\operatorname{CE}(\widehat{y}_{bqw},y_{bqw}),\\
r_{bw}
&=1-\frac{1}{C}\sum_{c=1}^{C}m_{bcw},\\
\mathcal{L}_{\mathrm{mtp}}
&=\frac{1}{B}\sum_{b=1}^{B}
\frac{\sum_{w=1}^{W}r_{bw}\ell_{bw}}
{\sum_{w=1}^{W}r_{bw}}.
\end{align}
Here, $B$ is the batch size, and $b$, $q$, $w$ and $c$ index samples, latent queries, temporal positions and channels, respectively. A value of $m_{bcw}=1$ marks a visible channel.

\textbf{Pretraining setup.} Pretraining used a 95\% training and 5\% validation split. The tokenizer and BrainOmni2 were trained using bfloat16 and AdamW ($\beta_1=0.9$, $\beta_2=0.95$, $\epsilon=10^{-6}$), with a weight decay of 0.01 and gradient norms clipped at 5. The pretraining comparisons used 100,000 updates for both models. The learning rate increased to $5\times10^{-4}$ over the first 10\% of updates and then followed a cosine schedule to 5\% of the peak. Each run used eight NVIDIA H200 GPUs and took 15.48 h for the tokenizer and 14.25 h for BrainOmni2.

\subsection{Downstream datasets and partitions}\label{sec:downstream-datasets}
Sequence-level decoding, which predicts one label per input segment, comprised 23 unimodal tasks and five multimodal tasks with synchronous EEG--MEG or EEG--iEEG recordings. Frame-level decoding used four speech listening datasets and one typing dataset. Supplementary Section~S3 details the task, labels, preprocessing and partitioning of each dataset, and Supplementary Tables~S3 and~S4 list the resulting dataset statistics after preprocessing, which can differ from those of the original datasets.

Across the 28 sequence-level tasks, partitioning followed two regimes. Twenty-two tasks used five-fold cross-subject splits with three training seeds per fold, reserving one fold for testing and splitting the remaining four into training and validation sets. Because iEEG channel configurations vary across subjects, BrainTreebank, following Population Transformer~\cite{methodPopulationTransformer2025}, and VerbalWM instead used per-subject splits to accommodate specialist models incompatible with cross-device inputs, dividing the samples of each subject into training, validation and test sets, with the test set of each subject treated as one fold. Because the models differ in architecture and parameter count, we tuned on a separate holdout split partitioned differently from the final evaluation split to reach ideal settings for each model. For Encoder Async, we adopted the original hyperparameter settings of Brain2Qwerty v2~\cite{baselineBrain2QwertyV2_2026}.

\subsection{Downstream evaluation}\label{sec:downstream-evaluation}

Across all experiments, full finetuning of foundation models proceeded in two stages. First, the task head was trained with the backbone frozen so that the randomly initialised head could adapt without disturbing the pretrained features. Second, the task head and backbone were updated jointly. Frozen-backbone probing trained only the task head. Specialist models were trained end-to-end. Classification was evaluated by balanced accuracy, the mean recall across classes. Supplementary Section~S4 details input representations, feature aggregation, task heads and adaptation procedures for each baseline model.

\textbf{Sequence-level decoding.} For BrainOmni2, the task head flattened the \texttt{[CLS]} outputs from all latent queries and passed them through RMSNorm and a linear layer. Under per-subject splits, within-subject finetuning trained a separate model on each subject, whereas multi-subject finetuning trained one model on the training sets of all subjects. For multimodal tasks, dual-modality finetuning and finetuning on either modality alone used the same paired samples and partitions.

Seed-averaged fold scores served as the units for single-task mean balanced accuracy and s.e.m., and for two-sided paired $t$-tests in the pretraining comparisons (Fig.~\ref{fig:joint-pretraining}). Multi-task summaries within each modality used either fold-averaged balanced accuracy, which weights all seed-averaged fold scores equally (Fig.~\ref{fig:joint-pretraining}), or task-averaged balanced accuracy, which weights task means equally (Fig.~\ref{fig:sequence-level-decoding-d},\ref{sub@fig:sequence-level-decoding-e}), with significance in Fig.~\ref{fig:sequence-level-decoding-d} assessed across task means. Downstream sequence-level benchmarks (Fig.~\ref{fig:sequence-level-decoding-a}--\ref{sub@fig:sequence-level-decoding-c}) and transfer evaluations (Fig.~\ref{fig:transfer}) used two-sided cluster-robust paired $t$-tests clustered by subject, with sample-level predictions weighted by fold and class to match differences in single-task mean balanced accuracy. Multiple-comparison corrections followed the figure captions, using Holm correction in Fig.~\ref{fig:joint-pretraining} and Fig.~\ref{fig:sequence-level-decoding-d}, Benjamini--Hochberg correction in Fig.~\ref{fig:sequence-level-decoding-a}--\ref{sub@fig:sequence-level-decoding-c}, and no correction elsewhere.

Evaluations with reduced training data or channels used the original partitions, reducing one factor while keeping the other at full size, with iEEG channel reduction restricted to the four multichannel BrainTreebank tasks. In both cases, smaller subsets were nested within larger ones, with training data subsampled to preserve class proportions and channel subsets fixed per subject.

\textbf{Frame-level decoding.} Frame-level decoding predicts a label at each output frame. The task head flattened the latent query features at each frame and passed them through RMSNorm and a linear layer. Subject scores served as the units for means, s.e.m. and two-sided paired $t$-tests across subjects on multi-subject datasets, with no test performed on the single-subject LibriBrain dataset.

Auditory decoding classified each 125 ms frame of 10 s speech listening segments as vowel, consonant or silence, using MEG from LibriBrain~\cite{datasetLibriBrain2025}, MEG-MASC~\cite{datasetMEGMASC2023} and Armeni~\cite{datasetArmeni2022} and EEG from Broderick~\cite{datasetBroderick2018} (Supplementary Section~S3). Segments spanned audio onset to the offset of the last annotated phoneme. Each frame took the label of the phoneme with the longest temporal overlap, and phonemes without a valid mapping to these categories were ignored. The frames of ignored phonemes were excluded from both the numerator and the denominator of the error rate. Partitions were assigned by story, session or run, so that the same speech material did not appear in more than one partition. Frame error rate was defined as the proportion of misclassified frames in a segment. It was averaged over segments within each subject and then across subjects to give the mean frame error rate, while each category was also assessed by its F1 score averaged across subjects. We compared BrainOmni2 with CTNet and EEGNet on all four datasets and with BBL~\cite{baselineBBL2025}, a model developed for speech decoding, on the MEG datasets.

Typing decoding reconstructed the character sequences typed by subjects from the MEG recordings of SpanishBCBL~\cite{datasetSpanishBCBL2026} (Supplementary Section~S3). We followed the connectionist temporal classification (CTC) approach of Brain2Qwerty v2~\cite{baselineBrain2QwertyV2_2026}, which decodes continuous MEG without known keystroke onsets, adopting its text normalisation and data partitions. We also adopted its auxiliary supervision scheme, applying the shared CTC task head directly to the QSA encoder output to provide gradients to earlier layers. For BrainOmni2, the stride of the temporal encoder was halved to give a 16\,Hz frame rate. The baseline, Encoder Async, is the CTC encoder of Brain2Qwerty v2 without the word-level aligner and language model. Both encoders were evaluated with and without subject embeddings, which were implemented in BrainOmni2 as two residual linear transformations of the feature stream with 0.53M parameters per subject and in Encoder Async as described for Brain2Qwerty v2 with 1.32M parameters per subject. Sentence CER was averaged within each subject and then across subjects to give the mean CER.

\textbf{Transfer evaluation.} Transfer was evaluated between independent datasets and between synchronously recorded modalities. Zero-shot decoding applied the backbone and task head finetuned on the source task directly to the target test set. Frozen-backbone probing on the target task trained only a new task head on target data, using either the pretrained backbone, termed the pretrained probe, or the backbone finetuned on the source task, termed the transfer probe. Full target finetuning, which adapted both the backbone and task head to the target task, served as a reference. Classes of independent datasets were matched by label meaning, whereas synchronous recordings shared identical labels. For cross-subject tasks, zero-shot decoding and the transfer probe used the source model of the same fold and seed, whereas VerbalWM used the multi-subject source model. Synchronous source and target tasks shared partitions, so target test samples were excluded from source finetuning.

\subsection{Cortical associations of latent queries}\label{sec:cortical-associations}

We related the latent queries of BrainOmni2 to cortical regions by comparing their attention over sensors with anatomy-based inverse operators used only in this post hoc analysis. Across five datasets, we analysed nine dataset--modality conditions: EEG and MEG separately in the Kymata, Somatomotor and Face datasets, MEG in the Armeni dataset, and scalp EEG and iEEG in the VerbalWM dataset. The Kymata conditions used only the English recording subset. For the Kymata, Somatomotor, Face and Armeni datasets, minimum-norm inverse operators were constructed using individual MRI surfaces and three-layer boundary-element models. VerbalWM used fsaverage anatomy with standard scalp EEG positions and published MNI coordinates for iEEG electrodes (Supplementary Section~S5). Three randomly initialised models were analysed in the same way as the pretrained model.

\textbf{Query--ROI association matrix.} At temporal position $w$, let $A_{w\ell h}\in\mathbb R^{(Q+C)\times(Q+C)}$ denote token attention for head $h$ in QSA block $\ell$, with $Q=32$ queries and $C$ sensors. Attention rollout~\cite{abnar2020rollout} averaged eight heads and propagated four blocks with identity residuals:
\begin{equation}
\bar A_{w\ell}=\frac18\sum_{h=1}^{8}A_{w\ell h},\qquad
L_{w0}=I,\qquad L_{w\ell}=\tfrac12(I+\bar A_{w\ell})L_{w,\ell-1}.
\label{eq:attention-rollout}
\end{equation}
We retained the query-to-sensor block of $L_{w4}$ with its original attention weights, averaged over temporal positions within each window and then averaged across windows, yielding $G\in\mathbb R^{Q\times C}$ for each recording.

The cortical-normal minimum-norm inverse operator $\mathcal K\in\mathbb R^{V\times C}$ supplied sensor weights for each cortical vertex~\cite{gramfort2013mne}. With sensor order aligned, the query--vertex association was
\begin{equation}
S_{qv}=\frac{\langle G_q,|\mathcal K_v|\rangle}{\|G_q\|_2\,\|\mathcal K_v\|_2}.
\label{eq:query-vertex-association}
\end{equation}
We averaged vertex associations within each of the $P=68$ cortical regions of the aparc atlas~\cite{methodDesikan2006}, then averaged recordings within subjects and subjects within each condition to obtain $\bar S\in\mathbb R^{Q\times P}$. For the group template, we first averaged the EEG and MEG matrices within each of Kymata, Somatomotor and Face with equal weight. These three dataset matrices, the Armeni matrix and the VerbalWM scalp EEG matrix then contributed equally to the template (Supplementary Table~S5). For either a condition or the group template, we removed the mean for each query and each ROI and added back the grand mean:
\begin{equation}
R_{qr}=\bar S_{qr}-\frac{1}{P}\sum_{r'=1}^{P}\bar S_{qr'}
-\frac{1}{Q}\sum_{j=1}^{Q}\bar S_{jr}
+\frac{1}{QP}\sum_{j=1}^{Q}\sum_{r'=1}^{P}\bar S_{jr'}.
\label{eq:association-centring}
\end{equation}
Each row of $R$ gives the cortical association map of one query. Its entries describe the relative alignment of query attention with the inverse sensor weights of each ROI. ROIs were matched across recordings by name and displayed on the fsaverage surface.

\textbf{Spatial selectivity, correspondence and reproducibility.} Spatial selectivity was quantified on the original association scale by the RMS amplitude of the matrix for each condition,
\begin{equation}
\Delta(R)=\left[\frac{1}{QP}\sum_{q=1}^{Q}\sum_{r=1}^{P}R_{qr}^{2}\right]^{1/2}.
\label{eq:spatial-selectivity}
\end{equation}
Larger $\Delta$ indicates greater spatial selectivity, that is, more query-specific variation across ROIs after removing additive query and ROI effects. Fig.~\ref{fig:cortical-associations-c} pairs pretrained RMS with the mean RMS of three random initialisations in each of the nine conditions.

For two centred association matrices $R$ and $R'$, correspondence was the Pearson correlation of the same query across the 68 ROIs, averaged over queries:
\begin{equation}
\rho(R,R')=\frac1Q\sum_{q=1}^{Q}\operatorname{corr}_{r}(R_{qr},R'_{qr}).
\label{eq:same-query-correspondence}
\end{equation}
Reproducibility over time was assessed by applying Eq.~\eqref{eq:same-query-correspondence} to the association matrix of each window and the mean association matrix of the opposite half of the same recording, followed by averaging over windows and recordings within subjects, with inverse operators fixed within each recording. Reproducibility across subjects was assessed by applying the same measure to the association matrices of every unique subject pair in a condition, and each displayed subject value averaged its comparisons with the other subjects. Both analyses used the nine conditions. Because subject pairs and parameter states were shared across comparisons, these analyses were summarised descriptively without independent-sample tests.

Applying the same measure to every pair of pretrained and randomly initialised matrices yielded the $18\times18$ matrix in Fig.~\ref{fig:cortical-associations-b}, which shows one random initialisation. Correlations were computed separately for each initialisation before any summary.

\textbf{Projection of task head weights.} We used the trained decoding heads described in Supplementary Section~S5. These were the heads for auditory pitch discrimination in SINGSING (four pitch classes), face perception in Face (famous, unfamiliar and scrambled faces), motor imagery in BCI-IV-2a (left hand, right hand, both feet and tongue) and stage decoding in VerbalWM-stage (encoding, maintenance and retrieval), with the labels and partitions of each task given in Supplementary Section~S3. Each task head applied RMSNorm and a linear layer to $Q\times D$ query features, with $D=512$. For $K$ classes, let $W\in\mathbb R^{K\times Q\times D}$ be linear coefficients and $\gamma\in\mathbb R^{Q\times D}$ the RMSNorm scales. Coefficients centred across classes and normalised query weights were
\begin{equation}
\begin{aligned}
B_{kqd}&=\gamma_{qd}\left(W_{kqd}-\frac1K\sum_{j=1}^{K}W_{jqd}\right),\\
p_{kq}&=\frac{\|B_{kq:}\|_2}{\sum_{i=1}^{Q}\|B_{ki:}\|_2},\qquad
p_q=\frac{\|B_{:q:}\|_F}{\sum_{i=1}^{Q}\|B_{:i:}\|_F},\\
m_{kr}&=\sum_{q=1}^{Q}\bar p_{kq}R_{qr},\qquad
m_r=\sum_{q=1}^{Q}\bar p_qR_{qr}.
\end{aligned}
\label{eq:task-head-projection}
\end{equation}
Here $k,q,d$ index classes, queries and features. Class centring removes coefficients shared by all logits, and the norms summarise coefficient magnitude, giving normalised $K\times Q$ query weights and $K\times P$ weighted cortical association maps. For each task, the overbars denote the mean normalised query weights across its trained heads. The reference association matrix $R$ stays fixed as task head coefficients vary. For SINGSING, Face and BCI-IV-2a, the reference was the equal-weight mean of the Kymata, Somatomotor and Armeni dataset matrices, and VerbalWM used its iEEG matrix.

\textbf{Query removal with a fixed task head.} Let $u_{nqd}$ be the RMSNorm output for sample $n$ and $b_k$ the bias of the linear layer. Removing query set $\mathcal S$ gives
\begin{equation}
z_{nk}=b_k+\sum_{q,d}W_{kqd}u_{nqd},\qquad
z^{(-\mathcal S)}_{nk}=b_k+\sum_{q\notin\mathcal S,d}W_{kqd}u_{nqd}.
\label{eq:query-removal}
\end{equation}
Selected query blocks were zeroed after RMSNorm, preserving the normalisation denominator, remaining features and bias. Parameters and test samples remained fixed, and dropout was disabled. Sets of 1, 2, 4, 8 and 16 queries with the highest or lowest weights were selected by ranking $p_q$, and 20 uniformly sampled sets of each size supplied a random-removal reference. Random selections were averaged within models and seeds within folds before performance was summarised across folds.

\backmatter

\clearpage
\begingroup
\setcounter{figure}{0}
\renewcommand{\thefigure}{\arabic{figure}}
\renewcommand{\theHfigure}{extended.\arabic{figure}}
\renewcommand{\figurename}{Extended Data Fig.}
\begin{figure}[p]
\centering
\includegraphics[width=\linewidth]{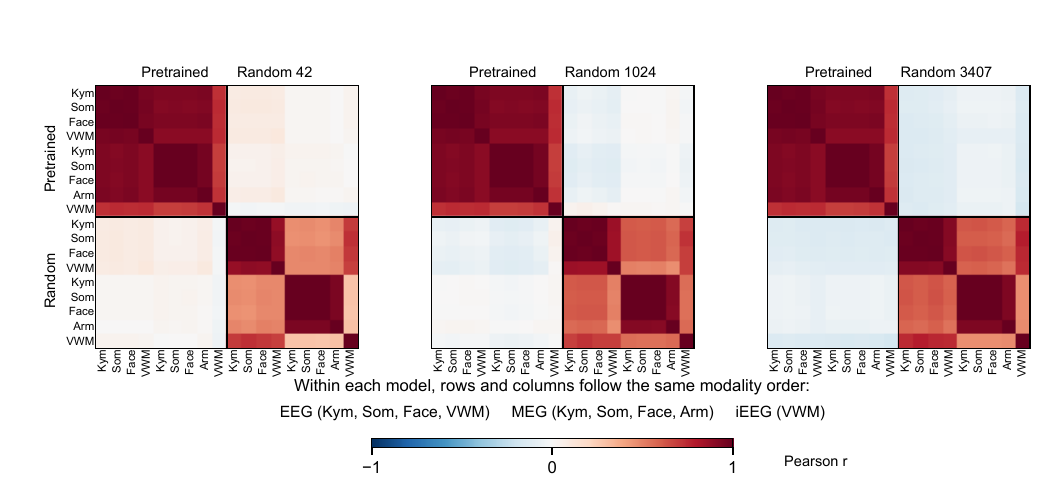}
\caption{\textbf{Correspondence across datasets and modalities for each random initialisation.} Each cell averages 32 correlations of the same query across 68 ROIs between the association matrices of two conditions. Each $18\times18$ matrix contains pretrained matrices for nine conditions followed by their counterparts from one random initialisation. The two cross-model blocks compare pretrained and random association maps. Both axes group conditions by modality: EEG (Kymata, Somatomotor, Face and VerbalWM), MEG (Kymata, Somatomotor, Face and Armeni) and iEEG (VerbalWM). Dataset labels follow Fig.~\ref{fig:cortical-associations-b}. Each randomly initialised model remains fixed across inputs, and the pretrained model also remains fixed across datasets. Self-correlations equal one and all scales are $[-1,1]$. Shared-dataset pairs are descriptive comparisons.}\label{fig:initialisation-cross-dataset}
\end{figure}
\begin{figure}[p]
\centering
\includegraphics[width=\linewidth]{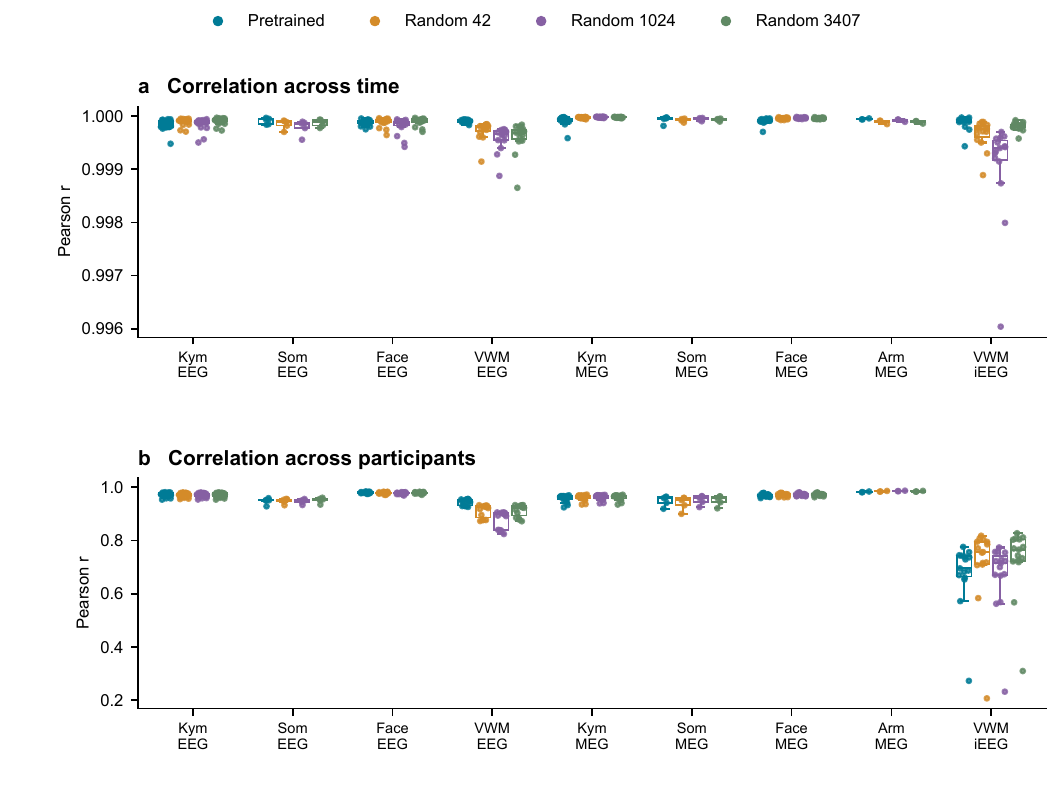}
\caption{\textbf{Reproducibility over time and across subjects under initialisation controls.} \panellabel{a}{fig:initialisation-reproducibility-a}\textbf{a}, Each dot averages the correlations between each window and the opposite half of its recording for one subject over queries, windows and recordings. \panellabel{b}{fig:initialisation-reproducibility-b}\textbf{b}, Each dot averages the correlations of the same query between that subject and all other subjects in its condition. Both panels cover the same nine conditions as Fig.~\ref{fig:cortical-associations-d},\ref{sub@fig:cortical-associations-e}. Boxes show medians and interquartile ranges, whiskers follow the 1.5-IQR rule and all subject summaries are overlaid. Colours identify pretrained and three fixed random initialisations. The same subjects, windows, ROIs and aggregation were used for all model states. Shared pairs and repeated states do not supply independent-sample tests. Kym, Som, Arm and VWM denote Kymata, Somatomotor, Armeni and VerbalWM.}\label{fig:initialisation-reproducibility}
\end{figure}
\begin{figure}[p]
\centering
\includegraphics[width=\linewidth,height=0.888\textheight,keepaspectratio]{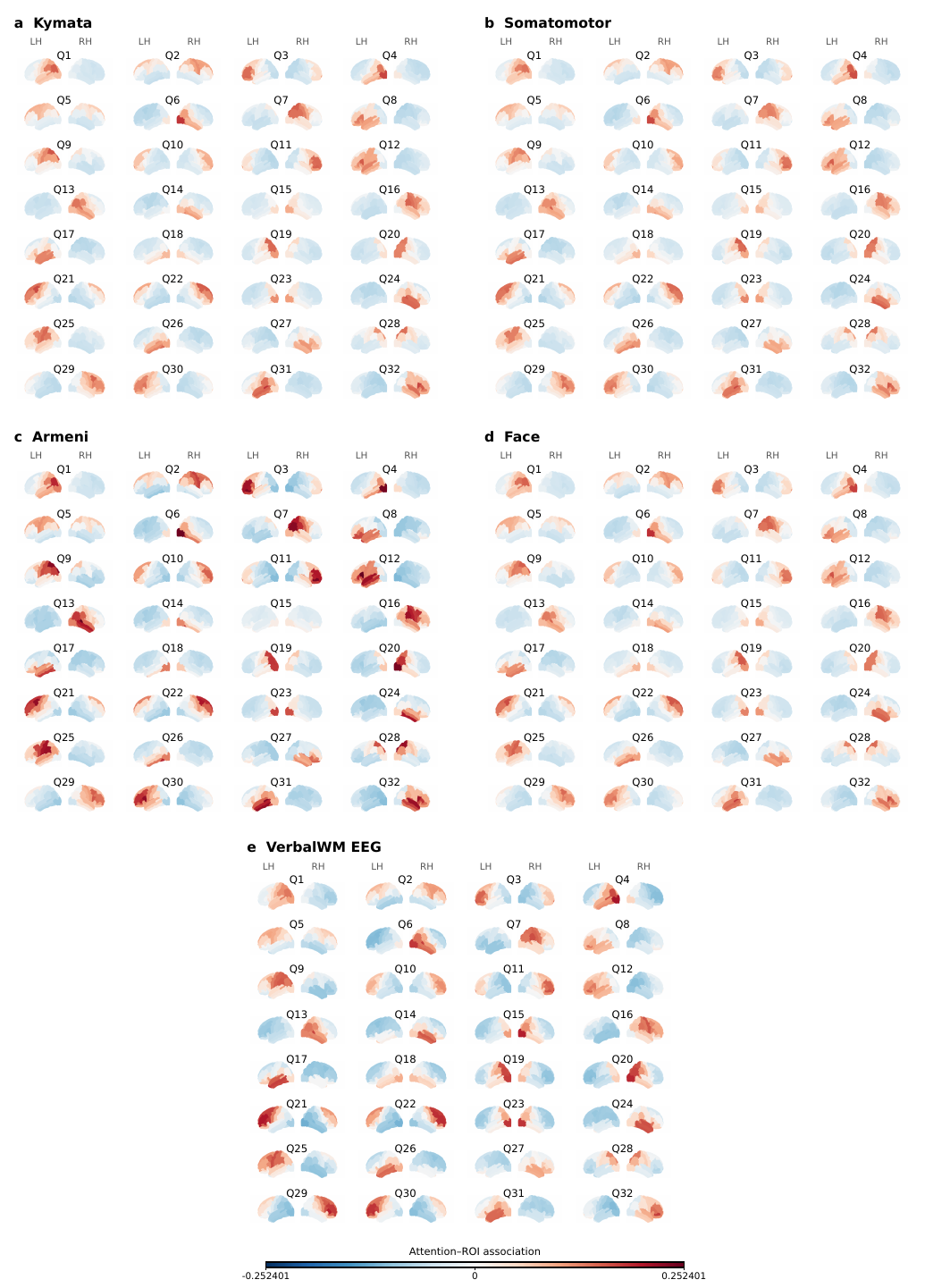}
\caption{\textbf{Cortical association maps for the five datasets in the group template.} Maps average recordings within subjects and subjects within each dataset, with additive query and ROI effects removed. \panellabel{a}{fig:dataset-association-maps-a}\textbf{a}, Kymata. \panellabel{b}{fig:dataset-association-maps-b}\textbf{b}, Somatomotor. \panellabel{c}{fig:dataset-association-maps-c}\textbf{c}, Armeni. \panellabel{d}{fig:dataset-association-maps-d}\textbf{d}, Face. \panellabel{e}{fig:dataset-association-maps-e}\textbf{e}, VerbalWM scalp EEG. Panels a, b and d each show the mean of separate EEG and MEG maps. Each panel shows all 32 queries, with the cortical display and common symmetric association scale used in Fig.~\ref{fig:cortical-associations-a}. LH/RH denote anatomical hemispheres.}\label{fig:dataset-association-maps}
\end{figure}
\begin{figure}[p]
\centering
\includegraphics[width=\linewidth]{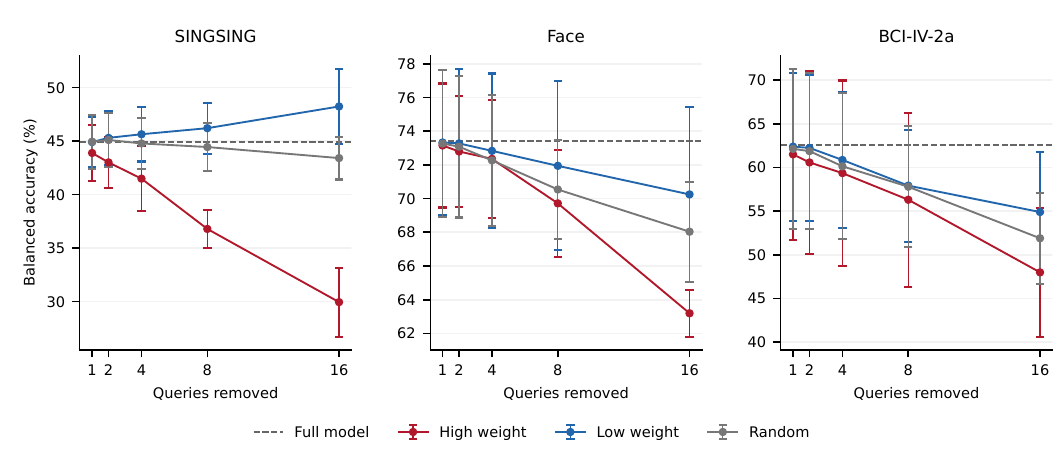}
\caption{\textbf{Query removal with fixed task heads.} Points show means across five folds after averaging three seeds within each fold, and error bars are descriptive SDs across fold means. Queries with the highest and lowest weights are identified within each trained model by ranking $p_q$ in Eq.~\eqref{eq:task-head-projection}, and removal follows Eq.~\eqref{eq:query-removal}. Dashed lines denote unablated baselines.}\label{fig:query-removal}
\end{figure}

\clearpage
\endgroup

\bmhead{Acknowledgements}
The MEG UK data were collected by researchers supported by the MRC UK MEG Partnership Grant (MR/K005464/1) and provided by CUBRIC at Cardiff University. We thank Zhenjie Wang for helpful discussions on the intracranial recordings.
\section*{Declarations}

\subsection*{Funding}

This work was supported by a National Natural Science Foundation of China (NSFC) grant to C.Z. (62476151). Both A.T. and Q.X. received funding from Neuroverse FZCO.

\subsection*{Competing interests}

W.W., X.X., B.Z. and both authors with the initials C.Z. are employed by Shanghai Artificial Intelligence Laboratory, where Q.X. and J.Z. are interns. The remaining authors declare no competing interests.

\subsection*{Ethics approval and consent to participate}

This study used previously collected public datasets and one private OPM-MEG dataset. All public datasets had received ethics approval and informed consent in their original studies. Collection of the private OPM-MEG dataset was approved by the Biomedical Ethics Committee of Beihang University (approval no. BM20240324), and written informed consent was obtained from all participants, or their legal guardians where applicable, prior to data acquisition. As the present study involved secondary processing of fully de-identified recordings, no additional ethics approval was required.

\subsection*{Data availability}

All public pretraining and downstream evaluation datasets used in this study are listed with their repository identifiers and citations in Supplementary Table~S1 and Supplementary Section~S3. The MEG UK data are the property of the UK MEG Partnership under the curation of CUBRIC and cannot be redistributed by the authors. Access can be requested from CUBRIC at Cardiff University (\url{https://meguk.ac.uk/database/}). The private OPM-MEG dataset is the property of Beihang University and cannot be publicly redistributed due to participant privacy and data governance restrictions. Access for non-commercial academic research can be requested from Prof. Ming Ding at \href{mailto:mingding@buaa.edu.cn}{mingding@buaa.edu.cn} subject to institutional data sharing approval.

\subsection*{Code availability}

The pretrained checkpoint and code will be made available at \url{https://github.com/OpenTSLab/BrainOmni2}.

\subsection*{Author contributions}

Q.X. and C.Z. (corresponding author) conceived and designed the study. Q.X. designed the principal codebase, executed the model training, carried out the experiments and analyses and wrote the manuscript. Z.Y. carried out the interpretability analyses of the cortical associations of latent queries and wrote the relevant sections. J.Z. provided methodological advice and contributed to the writing. Z.Z. performed data preprocessing and contributed to the codebase. Y.C. and M.D. contributed to the collection of the OPM-MEG dataset. C.Z., W.W., Y.L. and A.T. contributed to discussions of the experiments and provided advice on the analyses and on drafting the manuscript. X.X. and B.Z. secured funding. C.Z. (corresponding author) supervised the research.

\bibliography{sn-bibliography}
\end{document}


\title[Short title]{Supplementary Information}

\maketitle

\noindent This Supplementary Information contains the composition of the pretraining corpus, the model architecture configuration, downstream dataset descriptions and preprocessing, baseline model details, cortical association analyses and Supplementary Tables~\ref{tab:pretraining-datasets}--\ref{tab:query-removal}.

\section{Pretraining corpus}\label{sec:supp-pretraining-corpus}
\begingroup
\tablebodyfont
\begin{longtable}{@{\extracolsep{\fill}}l l r r l@{}}
\caption{\textbf{Datasets in the pretraining corpus.} Participants, hours and channels describe the data after preprocessing and can therefore differ from those of the original datasets.}\label{tab:pretraining-datasets}\\
\toprule
Dataset & Modality & Participants & Hours & Channels\\
\midrule
\endfirsthead
\toprule
Dataset & Modality & Participants & Hours & Channels\\
\midrule
\endhead
\botrule
\endlastfoot
ds000246~\cite{datasetOpenNeuroDs000246} & MEG & 1 & 0.2 & 274 \\
ds000247~\cite{datasetOpenNeuroDs000247} & MEG & 4 & 1.0 & 270 \\
ds000248~\cite{datasetOpenNeuroDs000248} & EEG--MEG & 1 & 0.1 & 364 \\
ds001785~\cite{datasetOpenNeuroDs001785} & EEG & 18 & 24.4 & 63 \\
ds001787~\cite{datasetOpenNeuroDs001787} & EEG & 24 & 26.9 & 64 \\
ds001849~\cite{datasetOpenNeuroDs001849,htaDs001849Freedberg2020} & EEG & 20 & 20.8 & 30 \\
ds001971~\cite{datasetOpenNeuroDs001971} & EEG & 20 & 39.9 & 108 \\
ds002001~\cite{datasetOpenNeuroDs002001} & MEG & 1 & 0.0 & 274 \\
ds002218~\cite{datasetOpenNeuroDs002218,htaDs002218Comstock2021} & EEG & 18 & 16.5 & 32 \\
ds002312~\cite{datasetOpenNeuroDs002312} & MEG & 19 & 9.8 & 208 \\
ds002550~\cite{datasetOpenNeuroDs002550} & MEG & 1 & 0.8 & 272 \\
ds002578~\cite{datasetOpenNeuroDs002578} & EEG & 2 & 1.5 & 247 \\
ds002680~\cite{datasetOpenNeuroDs002680} & EEG & 14 & 20.9 & 31 \\
ds002691~\cite{datasetOpenNeuroDs002691} & EEG & 20 & 6.7 & 32 \\
ds002712~\cite{datasetOpenNeuroDs002712} & MEG & 25 & 9.9 & 306 \\
ds002718~\cite{datasetOpenNeuroDs002718} & EEG & 17 & 14.0 & 70 \\
ds002720~\cite{datasetOpenNeuroDs002720} & EEG & 18 & 17.8 & 19 \\
ds002721~\cite{datasetOpenNeuroDs002721} & EEG & 31 & 26.1 & 19 \\
ds002761~\cite{datasetOpenNeuroDs002761,htaDs002761Wimmer2020} & MEG & 25 & 28.7 & 273 \\
ds002778~\cite{datasetOpenNeuroDs002778} & EEG & 31 & 2.5 & 32 \\
ds002885~\cite{datasetOpenNeuroDs002885,htaDs002885Kandemir2020} & MEG & 2 & 0.1 & 273--306 \\
ds002908~\cite{datasetOpenNeuroDs002908,htaDs002908Patai2022} & MEG & 13 & 4.8 & 272--274 \\
ds003004~\cite{datasetOpenNeuroDs003004} & EEG & 33 & 47.5 & 134--229 \\
ds003039~\cite{datasetOpenNeuroDs003039} & EEG & 18 & 16.5 & 64--67 \\
ds003061~\cite{datasetOpenNeuroDs003061} & EEG & 13 & 7.8 & 64 \\
ds003082~\cite{datasetOpenNeuroDs003082,htaDs003082Falet2021} & MEG & 1 & 0.2 & 273 \\
ds003104~\cite{datasetOpenNeuroDs003104} & MEG & 1 & 0.2 & 306 \\
ds003194~\cite{datasetOpenNeuroDs003194} & EEG & 14 & 6.0 & 19 \\
ds003195~\cite{datasetOpenNeuroDs003195} & EEG & 10 & 3.6 & 19 \\
ds003352~\cite{datasetOpenNeuroDs003352} & MEG & 18 & 47.8 & 306 \\
ds003392~\cite{datasetOpenNeuroDs003392,htaDs003392Zilber2014} & MEG & 11 & 0.8 & 306 \\
ds003458~\cite{datasetOpenNeuroDs003458} & EEG & 23 & 10.4 & 63 \\
ds003474~\cite{datasetOpenNeuroDs003474,htaDs003474Cavanagh2019} & EEG & 121 & 36.5 & 62 \\
ds003478~\cite{datasetOpenNeuroDs003478} & EEG & 122 & 23.4 & 62 \\
ds003483~\cite{datasetOpenNeuroDs003483} & MEG & 21 & 10.9 & 306 \\
ds003490~\cite{datasetOpenNeuroDs003490} & EEG & 50 & 12.8 & 63 \\
ds003509~\cite{datasetOpenNeuroDs003509} & EEG & 2 & 1.1 & 63 \\
ds003517~\cite{datasetOpenNeuroDs003517} & EEG & 17 & 13.0 & 63 \\
ds003518~\cite{datasetOpenNeuroDs003518} & EEG & 110 & 89.9 & 63 \\
ds003519~\cite{datasetOpenNeuroDs003519} & EEG & 27 & 20.5 & 63 \\
ds003522~\cite{datasetOpenNeuroDs003522} & EEG & 96 & 56.6 & 62--63 \\
ds003523~\cite{datasetOpenNeuroDs003523} & EEG & 91 & 84.1 & 62--63 \\
ds003555~\cite{datasetOpenNeuroDs003555,htaDs003555Cserpan2021} & EEG & 15 & 44.0 & 21 \\
ds003570~\cite{datasetOpenNeuroDs003570,htaDs003570Goldman2020} & EEG & 28 & 18.3 & 64 \\
ds003602~\cite{datasetOpenNeuroDs003602} & EEG & 118 & 149.4 & 31 \\
ds003620~\cite{datasetOpenNeuroDs003620,htaDs003620Liebherr2021} & EEG & 42 & 46.2 & 32 \\
ds003626~\cite{datasetOpenNeuroDs003626} & EEG & 10 & 12.9 & 8 \\
ds003633~\cite{datasetOpenNeuroDs003633} & MEG & 11 & 19.2 & 272 \\
ds003638~\cite{datasetOpenNeuroDs003638} & EEG & 56 & 40.0 & 64 \\
ds003645~\cite{datasetOpenNeuroDs003645} & EEG + EEG--MEG & 18 & 29.6 & 70--380 \\
ds003655~\cite{datasetOpenNeuroDs003655,htaDs003655Pavlov2021} & EEG & 154 & 129.3 & 19 \\
ds003682~\cite{datasetOpenNeuroDs003682} & MEG & 28 & 31.7 & 272 \\
ds003688~\cite{datasetOpenNeuroDs003688,htaDs003688Berezutskaya2022} & iEEG & 51 & 8.6 & 48--173 \\
ds003690~\cite{datasetOpenNeuroDs003690,htaDs003690Ribeiro2019Aging,htaDs003690Ribeiro2019NeuroImage} & EEG & 75 & 47.8 & 59 \\
ds003703~\cite{datasetOpenNeuroDs003703} & MEG & 34 & 21.5 & 306 \\
ds003710~\cite{datasetOpenNeuroDs003710,htaDs003710Puglia2022,htaDs003710Puglia2020} & EEG & 13 & 9.1 & 32 \\
ds003739~\cite{datasetOpenNeuroDs003739,htaDs003739Peterson2018} & EEG & 30 & 20.6 & 128 \\
ds003753~\cite{datasetOpenNeuroDs003753} & EEG & 25 & 10.1 & 59--63 \\
ds003766~\cite{datasetOpenNeuroDs003766} & EEG & 31 & 40.8 & 129 \\
ds003775~\cite{datasetOpenNeuroDs003775,htaDs003775HatlestadHall2022} & EEG & 59 & 4.7 & 64 \\
ds003800~\cite{datasetOpenNeuroDs003800} & EEG & 13 & 1.3 & 19 \\
ds003801~\cite{datasetOpenNeuroDs003801} & EEG & 19 & 13.0 & 24 \\
ds003810~\cite{datasetOpenNeuroDs003810,htaDs003810Peterson2020} & EEG & 10 & 5.1 & 15 \\
ds003822~\cite{datasetOpenNeuroDs003822} & EEG & 25 & 12.9 & 63 \\
ds003825~\cite{datasetOpenNeuroDs003825,htaDs003825Grootswagers2022} & EEG & 50 & 46.4 & 63--127 \\
ds003848~\cite{datasetOpenNeuroDs003848,htaDs003848Demuru2022} & iEEG & 6 & 20.3 & 44--110 \\
ds003885~\cite{datasetOpenNeuroDs003885} & EEG & 24 & 27.0 & 127 \\
ds003887~\cite{datasetOpenNeuroDs003887} & EEG & 24 & 26.8 & 127 \\
ds003922~\cite{datasetOpenNeuroDs003922} & MEG & 13 & 16.1 & 306 \\
ds003969~\cite{datasetOpenNeuroDs003969} & EEG & 98 & 61.2 & 64 \\
ds003987~\cite{datasetOpenNeuroDs003987} & EEG & 23 & 52.1 & 64 \\
ds004000~\cite{datasetOpenNeuroDs004000} & EEG & 38 & 9.2 & 128 \\
ds004010~\cite{datasetOpenNeuroDs004010} & EEG & 24 & 26.5 & 32--64 \\
ds004012~\cite{datasetOpenNeuroDs004012,htaDs004012Mustapha2016} & EEG--MEG & 30 & 14.3 & 367 \\
ds004015~\cite{datasetOpenNeuroDs004015} & EEG & 36 & 47.3 & 18 \\
ds004017~\cite{datasetOpenNeuroDs004017} & EEG & 21 & 11.6 & 64 \\
ds004018~\cite{datasetOpenNeuroDs004018,htaDs004018Grootswagers2019} & EEG & 16 & 11.8 & 63 \\
ds004019~\cite{datasetOpenNeuroDs004019} & EEG & 62 & 19.1 & 128 \\
ds004022~\cite{datasetOpenNeuroDs004022} & EEG & 7 & 4.7 & 18 \\
ds004043~\cite{datasetOpenNeuroDs004043,htaDs004043Moerel2022} & EEG & 20 & 18.2 & 63 \\
ds004067~\cite{datasetOpenNeuroDs004067,htaDs004067Yoder2022} & EEG & 79 & 58.9 & 63 \\
ds004078~\cite{datasetOpenNeuroDs004078} & MEG & 12 & 66.7 & 306 \\
ds004080~\cite{datasetOpenNeuroDs004080,htaDs004080VanBlooijs2023} & iEEG & 74 & 89.4 & 48--116 \\
ds004100~\cite{datasetOpenNeuroDs004100} & iEEG & 58 & 42.5 & 12--229 \\
ds004107~\cite{datasetOpenNeuroDs004107,htaDs004107Weisend2007} & MEG & 8 & 21.9 & 306 \\
ds004147~\cite{datasetOpenNeuroDs004147} & EEG & 12 & 9.6 & 31 \\
ds004148~\cite{datasetOpenNeuroDs004148} & EEG & 60 & 29.5 & 60--61 \\
ds004151~\cite{datasetOpenNeuroDs004151} & EEG & 57 & 13.3 & 128 \\
ds004152~\cite{datasetOpenNeuroDs004152} & EEG & 21 & 11.4 & 31 \\
ds004186~\cite{datasetOpenNeuroDs004186} & EEG & 1,423 & 25.1 & 128 \\
ds004196~\cite{datasetOpenNeuroDs004196} & EEG & 4 & 2.2 & 64 \\
ds004200~\cite{datasetOpenNeuroDs004200} & EEG & 20 & 14.1 & 31 \\
ds004212~\cite{datasetOpenNeuroDs004212} & MEG & 4 & 48.0 & 272 \\
ds004252~\cite{datasetOpenNeuroDs004252} & EEG & 16 & 10.7 & 127 \\
ds004256~\cite{datasetOpenNeuroDs004256} & EEG & 23 & 13.3 & 64 \\
ds004262~\cite{datasetOpenNeuroDs004262} & EEG & 21 & 8.3 & 31 \\
ds004264~\cite{datasetOpenNeuroDs004264} & EEG & 21 & 7.5 & 31 \\
ds004276~\cite{datasetOpenNeuroDs004276} & MEG & 12 & 3.4 & 156 \\
ds004295~\cite{datasetOpenNeuroDs004295} & EEG & 26 & 34.3 & 64 \\
ds004315~\cite{datasetOpenNeuroDs004315} & EEG & 50 & 21.1 & 59--63 \\
ds004317~\cite{datasetOpenNeuroDs004317} & EEG & 50 & 37.8 & 59 \\
ds004324~\cite{datasetOpenNeuroDs004324} & EEG & 25 & 18.4 & 28 \\
ds004330~\cite{datasetOpenNeuroDs004330} & MEG & 30 & 35.5 & 306 \\
ds004346~\cite{datasetOpenNeuroDs004346} & MEG & 1 & 0.4 & 306 \\
ds004347~\cite{datasetOpenNeuroDs004347} & EEG & 24 & 6.4 & 64 \\
ds004348~\cite{datasetOpenNeuroDs004348,htaDs004348Mikkelsen2017} & EEG & 9 & 85.2 & 8 \\
ds004357~\cite{datasetOpenNeuroDs004357,htaDs004357Grootswagers2024} & EEG & 16 & 11.3 & 127 \\
ds004367~\cite{datasetOpenNeuroDs004367} & EEG & 40 & 24.8 & 61--63 \\
ds004369~\cite{datasetOpenNeuroDs004369} & EEG & 19 & 16.8 & 4 \\
ds004370~\cite{datasetOpenNeuroDs004370,htaDs004370VanBlooijs2024} & iEEG & 7 & 10.2 & 35--80 \\
ds004389~\cite{datasetOpenNeuroDs004389} & EEG & 26 & 30.1 & 39 \\
ds004444~\cite{datasetOpenNeuroDs004444,htaDs004444Iwama2023} & EEG & 30 & 55.1 & 128 \\
ds004446~\cite{datasetOpenNeuroDs004446,htaDs004444Iwama2023} & EEG & 30 & 32.6 & 128 \\
ds004447~\cite{datasetOpenNeuroDs004447,htaDs004444Iwama2023} & EEG & 22 & 23.6 & 128 \\
ds004448~\cite{datasetOpenNeuroDs004448,htaDs004444Iwama2023} & EEG & 56 & 41.9 & 128 \\
ds004460~\cite{datasetOpenNeuroDs004460,htaDs004460Gramann2021} & EEG & 20 & 27.5 & 157 \\
ds004475~\cite{datasetOpenNeuroDs004475} & EEG & 30 & 26.9 & 113--128 \\
ds004477~\cite{datasetOpenNeuroDs004477} & EEG & 8 & 12.2 & 64 \\
ds004483~\cite{datasetOpenNeuroDs004483,htaDs004483AlRoumi2023} & EEG--MEG & 19 & 16.6 & 349--362 \\
ds004502~\cite{datasetOpenNeuroDs004502} & EEG & 38 & 73.9 & 63 \\
ds004505~\cite{datasetOpenNeuroDs004505} & EEG & 25 & 30.4 & 120 \\
ds004515~\cite{datasetOpenNeuroDs004515} & EEG & 54 & 20.6 & 59--63 \\
ds004517~\cite{datasetOpenNeuroDs004517} & EEG & 7 & 7.7 & 64 \\
ds004532~\cite{datasetOpenNeuroDs004532} & EEG & 110 & 49.6 & 63 \\
ds004551~\cite{datasetOpenNeuroDs004551} & iEEG & 113 & 75.7 & 34--146 \\
ds004561~\cite{datasetOpenNeuroDs004561} & EEG & 23 & 11.4 & 62 \\
ds004572~\cite{datasetOpenNeuroDs004572} & EEG & 52 & 52.8 & 58 \\
ds004574~\cite{datasetOpenNeuroDs004574} & EEG & 146 & 31.0 & 63 \\
ds004577~\cite{datasetOpenNeuroDs004577} & EEG & 82 & 17.4 & 19 \\
ds004579~\cite{datasetOpenNeuroDs004579} & EEG & 139 & 55.7 & 63 \\
ds004580~\cite{datasetOpenNeuroDs004580} & EEG & 147 & 36.5 & 63 \\
ds004582~\cite{datasetOpenNeuroDs004582} & EEG & 73 & 34.2 & 59 \\
ds004584~\cite{datasetOpenNeuroDs004584} & EEG & 149 & 6.6 & 63 \\
ds004587~\cite{datasetOpenNeuroDs004587} & EEG & 103 & 25.5 & 59 \\
ds004588~\cite{datasetOpenNeuroDs004588} & EEG & 42 & 5.0 & 20 \\
ds004595~\cite{datasetOpenNeuroDs004595} & EEG & 53 & 17.1 & 59--63 \\
ds004602~\cite{datasetOpenNeuroDs004602} & EEG & 364 & 173.9 & 128 \\
ds004603~\cite{datasetOpenNeuroDs004603} & EEG & 34 & 28.1 & 64 \\
ds004626~\cite{datasetOpenNeuroDs004626} & EEG & 52 & 21.4 & 62 \\
ds004635~\cite{datasetOpenNeuroDs004635,htaDs004635Bagdasarov2024} & EEG & 1 & 0.3 & 128 \\
ds004657~\cite{datasetOpenNeuroDs004657} & EEG & 24 & 26.1 & 64 \\
ds004660~\cite{datasetOpenNeuroDs004660} & EEG & 21 & 23.8 & 32 \\
ds004661~\cite{datasetOpenNeuroDs004661} & EEG & 17 & 10.2 & 64 \\
ds004706~\cite{datasetOpenNeuroDs004706} & EEG & 34 & 460.2 & 128 \\
ds004718~\cite{datasetOpenNeuroDs004718} & EEG & 45 & 19.4 & 58 \\
ds004738~\cite{datasetOpenNeuroDs004738,htaDs004738Bahners2024} & MEG & 4 & 0.2 & 125--306 \\
ds004770~\cite{datasetOpenNeuroDs004770} & iEEG & 10 & 8.7 & 1--128 \\
ds004784~\cite{datasetOpenNeuroDs004784,htaDs004784Downey2023} & EEG & 1 & 0.5 & 128 \\
ds004789~\cite{datasetOpenNeuroDs004789} & iEEG & 214 & 353.1 & 16--224 \\
ds004796~\cite{datasetOpenNeuroDs004796,htaDs004796Dzianok2024} & EEG & 79 & 43.9 & 127 \\
ds004802~\cite{datasetOpenNeuroDs004802} & EEG & 37 & 19.4 & 64 \\
ds004809~\cite{datasetOpenNeuroDs004809} & iEEG & 166 & 234.4 & 16--251 \\
ds004816~\cite{datasetOpenNeuroDs004816,htaDs004816Grootswagers2021} & EEG & 20 & 10.7 & 63 \\
ds004817~\cite{datasetOpenNeuroDs004817,htaDs004816Grootswagers2021} & EEG & 20 & 11.9 & 63 \\
ds004837~\cite{datasetOpenNeuroDs004837,htaDs004837LopezCaballero2023} & MEG + EEG--MEG & 57 & 2.6 & 306--370 \\
ds004840~\cite{datasetOpenNeuroDs004840} & EEG & 9 & 10.5 & 8 \\
ds004841~\cite{datasetOpenNeuroDs004841} & EEG & 20 & 27.6 & 64 \\
ds004842~\cite{datasetOpenNeuroDs004842} & EEG & 14 & 20.0 & 64 \\
ds004843~\cite{datasetOpenNeuroDs004843} & EEG & 14 & 28.7 & 64 \\
ds004844~\cite{datasetOpenNeuroDs004844} & EEG & 17 & 20.6 & 64 \\
ds004849~\cite{datasetOpenNeuroDs004849} & EEG & 1 & 0.5 & 64 \\
ds004850~\cite{datasetOpenNeuroDs004850} & EEG & 1 & 0.5 & 64 \\
ds004852~\cite{datasetOpenNeuroDs004852} & EEG & 1 & 0.5 & 64 \\
ds004853~\cite{datasetOpenNeuroDs004853} & EEG & 1 & 0.5 & 64 \\
ds004854~\cite{datasetOpenNeuroDs004854} & EEG & 1 & 0.5 & 64 \\
ds004855~\cite{datasetOpenNeuroDs004855} & EEG & 1 & 0.5 & 64 \\
ds004859~\cite{datasetOpenNeuroDs004859} & iEEG & 7 & 2.7 & 94--112 \\
ds004860~\cite{datasetOpenNeuroDs004860} & EEG & 31 & 16.4 & 32 \\
ds004865~\cite{datasetOpenNeuroDs004865} & iEEG & 42 & 81.7 & 32--168 \\
ds004883~\cite{datasetOpenNeuroDs004883} & EEG & 172 & 140.0 & 128 \\
ds004902~\cite{datasetOpenNeuroDs004902} & EEG & 57 & 7.0 & 60--61 \\
ds004942~\cite{datasetOpenNeuroDs004942} & EEG & 62 & 28.3 & 65 \\
ds004951~\cite{datasetOpenNeuroDs004951} & EEG & 11 & 25.8 & 63 \\
ds004993~\cite{datasetOpenNeuroDs004993} & iEEG & 3 & 0.2 & 106--160 \\
ds004995~\cite{datasetOpenNeuroDs004995,htaDs004995Moerel2024} & EEG & 20 & 16.2 & 127 \\
ds004998~\cite{datasetOpenNeuroDs004998} & MEG & 20 & 17.6 & 301--306 \\
ds005007~\cite{datasetOpenNeuroDs005007} & iEEG & 38 & 8.9 & 10--172 \\
ds005034~\cite{datasetOpenNeuroDs005034,htaDs005034Kasanov2025} & EEG & 25 & 34.9 & 128 \\
ds005059~\cite{datasetOpenNeuroDs005059} & iEEG & 67 & 125.4 & 16--188 \\
ds005065~\cite{datasetOpenNeuroDs005065} & MEG & 21 & 29.1 & 272--274 \\
ds005079~\cite{datasetOpenNeuroDs005079} & EEG & 1 & 3.6 & 63 \\
ds005087~\cite{datasetOpenNeuroDs005087,htaDs005087Robinson2025} & EEG & 20 & 14.5 & 63 \\
ds005089~\cite{datasetOpenNeuroDs005089} & EEG & 33 & 62.8 & 63 \\
ds005095~\cite{datasetOpenNeuroDs005095,htaDs005095Zhozhikashvili2024} & EEG & 48 & 16.9 & 63 \\
ds005106~\cite{datasetOpenNeuroDs005106,htaDs005106Grootswagers2025} & EEG & 42 & 5.5 & 32 \\
ds005107~\cite{datasetOpenNeuroDs005107} & MEG & 21 & 32.1 & 64 \\
ds005114~\cite{datasetOpenNeuroDs005114} & EEG & 91 & 124.3 & 62--63 \\
ds005121~\cite{datasetOpenNeuroDs005121,htaDs005121Siefert2024} & EEG & 34 & 40.5 & 64 \\
ds005131~\cite{datasetOpenNeuroDs005131} & EEG & 28 & 23.1 & 64 \\
ds005189~\cite{datasetOpenNeuroDs005189} & EEG & 30 & 19.3 & 62 \\
ds005241~\cite{datasetOpenNeuroDs005241} & MEG & 24 & 20.4 & 207 \\
ds005261~\cite{datasetOpenNeuroDs005261} & MEG & 17 & 17.2 & 240--243 \\
ds005273~\cite{datasetOpenNeuroDs005273} & EEG & 30 & 51.5 & 61 \\
ds005279~\cite{datasetOpenNeuroDs005279} & MEG & 30 & 10.5 & 274 \\
ds005296~\cite{datasetOpenNeuroDs005296,htaDs005296Emmorey2025} & EEG & 62 & 37.2 & 32 \\
ds005305~\cite{datasetOpenNeuroDs005305} & EEG & 165 & 13.9 & 64 \\
ds005307~\cite{datasetOpenNeuroDs005307} & EEG & 7 & 1.4 & 33--65 \\
ds005340~\cite{datasetOpenNeuroDs005340} & EEG & 15 & 35.3 & 2 \\
ds005342~\cite{datasetOpenNeuroDs005342} & EEG & 32 & 33.0 & 17 \\
ds005345~\cite{datasetOpenNeuroDs005345} & EEG & 25 & 19.2 & 64 \\
ds005346~\cite{datasetOpenNeuroDs005346} & MEG & 30 & 16.5 & 63--64 \\
ds005356~\cite{datasetOpenNeuroDs005356} & MEG + EEG--MEG & 83 & 29.7 & 306--428 \\
ds005363~\cite{datasetOpenNeuroDs005363} & EEG & 42 & 41.2 & 64 \\
ds005383~\cite{datasetOpenNeuroDs005383} & EEG & 30 & 8.0 & 30 \\
ds005397~\cite{datasetOpenNeuroDs005397,htaDs005397Hilton2025} & EEG & 26 & 27.9 & 63 \\
ds005403~\cite{datasetOpenNeuroDs005403} & EEG & 32 & 13.4 & 62 \\
ds005406~\cite{datasetOpenNeuroDs005406} & EEG & 29 & 15.5 & 63 \\
ds005410~\cite{datasetOpenNeuroDs005410,htaDs005410Pavlov2026} & EEG & 81 & 22.9 & 63 \\
ds005411~\cite{datasetOpenNeuroDs005411} & iEEG & 47 & 70.6 & 55--239 \\
ds005415~\cite{datasetOpenNeuroDs005415} & iEEG & 11 & 3.3 & 164--248 \\
ds005416~\cite{datasetOpenNeuroDs005416} & EEG & 23 & 24.7 & 59 \\
ds005420~\cite{datasetOpenNeuroDs005420} & EEG & 37 & 5.4 & 19 \\
ds005429~\cite{datasetOpenNeuroDs005429,htaDs005429Rutiku2024} & EEG & 15 & 14.4 & 62 \\
ds005489~\cite{datasetOpenNeuroDs005489} & iEEG & 37 & 67.5 & 16--156 \\
ds005491~\cite{datasetOpenNeuroDs005491} & iEEG & 18 & 22.5 & 16--128 \\
ds005494~\cite{datasetOpenNeuroDs005494} & iEEG & 20 & 28.0 & 16--128 \\
ds005505~\cite{datasetOpenNeuroDs005505,htaDs005505Shirazi2024,htaDs005505Alexander2017} & EEG & 136 & 118.2 & 128 \\
ds005506~\cite{datasetOpenNeuroDs005506,htaDs005505Shirazi2024,htaDs005505Alexander2017} & EEG & 149 & 128.4 & 128 \\
ds005507~\cite{datasetOpenNeuroDs005507,htaDs005505Shirazi2024,htaDs005505Alexander2017} & EEG & 184 & 159.8 & 128 \\
ds005508~\cite{datasetOpenNeuroDs005508,htaDs005505Shirazi2024,htaDs005505Alexander2017} & EEG & 324 & 263.4 & 128 \\
ds005509~\cite{datasetOpenNeuroDs005509,htaDs005505Shirazi2024,htaDs005505Alexander2017} & EEG & 330 & 256.9 & 128 \\
ds005510~\cite{datasetOpenNeuroDs005510,htaDs005505Shirazi2024,htaDs005505Alexander2017} & EEG & 135 & 104.0 & 128 \\
ds005511~\cite{datasetOpenNeuroDs005511,htaDs005505Shirazi2024,htaDs005505Alexander2017} & EEG & 378 & 280.1 & 128 \\
ds005512~\cite{datasetOpenNeuroDs005512,htaDs005505Shirazi2024,htaDs005505Alexander2017} & EEG & 257 & 179.6 & 128 \\
ds005516~\cite{datasetOpenNeuroDs005516,htaDs005505Shirazi2024,htaDs005505Alexander2017} & EEG & 430 & 250.2 & 128 \\
ds005522~\cite{datasetOpenNeuroDs005522} & iEEG & 49 & 66.9 & 56--188 \\
ds005523~\cite{datasetOpenNeuroDs005523} & iEEG & 20 & 36.9 & 56--188 \\
ds005557~\cite{datasetOpenNeuroDs005557} & iEEG & 16 & 25.5 & 60--128 \\
ds005558~\cite{datasetOpenNeuroDs005558} & iEEG & 7 & 7.7 & 64--128 \\
ds005565~\cite{datasetOpenNeuroDs005565} & EEG & 24 & 11.4 & 32 \\
ds005574~\cite{datasetOpenNeuroDs005574} & iEEG & 2 & 1.0 & 103--143 \\
ds005586~\cite{datasetOpenNeuroDs005586} & EEG & 23 & 33.5 & 60 \\
ds005594~\cite{datasetOpenNeuroDs005594} & EEG & 16 & 12.3 & 64 \\
ds005620~\cite{datasetOpenNeuroDs005620} & EEG & 21 & 13.5 & 62 \\
ds005672~\cite{datasetOpenNeuroDs005672} & EEG & 3 & 4.6 & 62 \\
ds005697~\cite{datasetOpenNeuroDs005697} & EEG & 46 & 71.0 & 62 \\
ds005779~\cite{datasetOpenNeuroDs005779} & EEG & 19 & 19.8 & 62 \\
ds005795~\cite{datasetOpenNeuroDs005795} & EEG & 19 & 5.4 & 63 \\
ds005815~\cite{datasetOpenNeuroDs005815} & EEG & 26 & 29.5 & 30 \\
ds005866~\cite{datasetOpenNeuroDs005866} & EEG & 60 & 16.0 & 32 \\
ds005868~\cite{datasetOpenNeuroDs005868} & EEG & 48 & 13.1 & 32 \\
ds005907~\cite{datasetOpenNeuroDs005907} & EEG & 53 & 14.2 & 33--61 \\
ds005932~\cite{datasetOpenNeuroDs005932} & EEG & 29 & 10.0 & 32 \\
ds005953~\cite{datasetOpenNeuroDs005953,htaDs005953Hermes2015,htaDs005953Hermes2017} & EEG & 1 & 0.1 & 117 \\
ds005960~\cite{datasetOpenNeuroDs005960} & EEG & 41 & 66.9 & 61 \\
ds006012~\cite{datasetOpenNeuroDs006012,htaDs006012SableMeyer2026} & MEG & 20 & 14.6 & 306 \\
ds006018~\cite{datasetOpenNeuroDs006018} & EEG & 127 & 50.7 & 26 \\
ds006036~\cite{datasetOpenNeuroDs006036,htaDs006036Ntetska2025} & EEG & 88 & 7.7 & 19 \\
ds006065~\cite{datasetOpenNeuroDs006065} & iEEG & 7 & 10.8 & 43--181 \\
ds006107~\cite{datasetOpenNeuroDs006107} & iEEG & 160 & 15.6 & 32--164 \\
ds006110~\cite{datasetOpenNeuroDs006110,htaDs006110Novelli2026,htaDs006110Stoliker2026} & EEG & 65 & 46.3 & 64 \\
ds006222~\cite{datasetOpenNeuroDs006222} & EEG & 30 & 23.4 & 32 \\
ds006260~\cite{datasetOpenNeuroDs006260} & EEG & 71 & 10.7 & 32 \\
ds006317~\cite{datasetOpenNeuroDs006317} & EEG & 2 & 34.5 & 61 \\
ds006334~\cite{datasetOpenNeuroDs006334} & MEG & 30 & 32.6 & 306 \\
ds006374~\cite{datasetOpenNeuroDs006374} & EEG & 36 & 14.4 & 32 \\
ds006386~\cite{datasetOpenNeuroDs006386} & EEG & 30 & 26.8 & 59 \\
ds006394~\cite{datasetOpenNeuroDs006394} & EEG & 33 & 16.8 & 16 \\
ds006434~\cite{datasetOpenNeuroDs006434} & EEG & 41 & 114.7 & 1--32 \\
ds006437~\cite{datasetOpenNeuroDs006437} & EEG & 9 & 16.7 & 64 \\
ds006446~\cite{datasetOpenNeuroDs006446} & EEG & 14 & 8.9 & 64 \\
ds006465~\cite{datasetOpenNeuroDs006465} & EEG & 20 & 16.2 & 32--72 \\
ds006466~\cite{datasetOpenNeuroDs006466} & EEG & 66 & 129.7 & 65 \\
ds006468~\cite{datasetOpenNeuroDs006468,htaDs006468Habersetzer2025} & MEG + EEG--MEG & 24 & 18.4 & 306--338 \\
ds006480~\cite{datasetOpenNeuroDs006480} & EEG & 68 & 71.5 & 65 \\
ds006525~\cite{datasetOpenNeuroDs006525} & EEG & 34 & 5.7 & 128 \\
ds006547~\cite{datasetOpenNeuroDs006547} & EEG & 31 & 39.2 & 63 \\
ds006563~\cite{datasetOpenNeuroDs006563} & EEG & 12 & 12.6 & 63 \\
ds006576~\cite{datasetOpenNeuroDs006576,htaDs006576McDevitt2026} & EEG & 31 & 53.1 & 66 \\
ds006593~\cite{datasetOpenNeuroDs006593} & EEG & 13 & 3.5 & 19 \\
ds006629~\cite{datasetOpenNeuroDs006629} & EEG--MEG & 17 & 4.0 & 270--296 \\
ds006647~\cite{datasetOpenNeuroDs006647} & EEG & 2 & 4.2 & 64 \\
ds006648~\cite{datasetOpenNeuroDs006648} & EEG & 19 & 37.0 & 64 \\
ds006720~\cite{datasetOpenNeuroDs006720,htaDs006720Herbst2026} & MEG & 23 & 29.6 & 293--306 \\
ds006735~\cite{datasetOpenNeuroDs006735} & EEG & 26 & 37.3 & 32--63 \\
ds006768~\cite{datasetOpenNeuroDs006768} & EEG & 29 & 6.2 & 64 \\
ds006801~\cite{datasetOpenNeuroDs006801} & EEG & 21 & 6.3 & 31 \\
ds006803~\cite{datasetOpenNeuroDs006803} & EEG & 63 & 45.9 & 8 \\
ds006817~\cite{datasetOpenNeuroDs006817} & EEG & 18 & 11.4 & 64 \\
ds006839~\cite{datasetOpenNeuroDs006839} & EEG & 35 & 13.2 & 29 \\
ds006840~\cite{datasetOpenNeuroDs006840,htaDs006840Cai2026} & EEG & 15 & 6.4 & 26--28 \\
ds006848~\cite{datasetOpenNeuroDs006848} & EEG & 20 & 28.2 & 63 \\
ds006861~\cite{datasetOpenNeuroDs006861} & EEG & 88 & 45.8 & 32 \\
ds006866~\cite{datasetOpenNeuroDs006866} & EEG & 68 & 56.0 & 62 \\
ds006890~\cite{datasetOpenNeuroDs006890} & iEEG & 2 & 42.5 & 30 \\
ds006897~\cite{datasetOpenNeuroDs006897} & EEG & 13 & 15.1 & 63 \\
ds006921~\cite{datasetOpenNeuroDs006921} & EEG & 38 & 16.9 & 64--124 \\
ds006923~\cite{datasetOpenNeuroDs006923} & EEG & 127 & 25.6 & 128 \\
ds006945~\cite{datasetOpenNeuroDs006945,htaDs006945Sarkar2026} & EEG & 5 & 2.0 & 59 \\
ds006979~\cite{datasetOpenNeuroDs006979} & EEG & 18 & 26.9 & 64 \\
ds007006~\cite{datasetOpenNeuroDs007006} & EEG & 10 & 3.6 & 64 \\
ds007012~\cite{datasetOpenNeuroDs007012} & EEG & 39 & 26.1 & 64 \\
ds007020~\cite{datasetOpenNeuroDs007020} & EEG & 92 & 4.0 & 63 \\
ds007052~\cite{datasetOpenNeuroDs007052} & EEG & 132 & 18.6 & 29 \\
ds007056~\cite{datasetOpenNeuroDs007056} & EEG & 129 & 15.6 & 27--29 \\
ds007069~\cite{datasetOpenNeuroDs007069} & EEG & 140 & 27.1 & 27--29 \\
ds007096~\cite{datasetOpenNeuroDs007096} & EEG & 162 & 28.7 & 27--29 \\
ds007119~\cite{datasetOpenNeuroDs007119} & iEEG & 1 & 0.1 & 60 \\
ds007137~\cite{datasetOpenNeuroDs007137} & EEG & 148 & 27.8 & 27--29 \\
ds007139~\cite{datasetOpenNeuroDs007139} & EEG & 154 & 34.7 & 29 \\
ds007162~\cite{datasetOpenNeuroDs007162} & EEG & 34 & 71.8 & 63 \\
ds007169~\cite{datasetOpenNeuroDs007169} & EEG & 8 & 2.3 & 19 \\
ds007172~\cite{datasetOpenNeuroDs007172,htaDs007172Reinke2025} & EEG & 97 & 24.0 & 29--32 \\
ds007175~\cite{datasetOpenNeuroDs007175} & EEG & 20 & 22.1 & 62 \\
ds007176~\cite{datasetOpenNeuroDs007176,htaDs007176HenaoIsaza2026} & EEG & 41 & 11.3 & 58 \\
ds007180~\cite{datasetOpenNeuroDs007180} & EEG & 12 & 17.0 & 63 \\
ds007181~\cite{datasetOpenNeuroDs007181} & EEG & 23 & 172.6 & 3 \\
ds007216~\cite{datasetOpenNeuroDs007216} & EEG & 24 & 33.1 & 31 \\
ds007221~\cite{datasetOpenNeuroDs007221} & EEG & 84 & 67.8 & 62 \\
ds007222~\cite{datasetOpenNeuroDs007222,htaDs007222Morris2026} & EEG & 15 & 2.1 & 64 \\
ds007262~\cite{datasetOpenNeuroDs007262} & EEG & 9 & 2.1 & 19 \\
ds007314~\cite{datasetOpenNeuroDs007314,htaDs007314Martzoukou2026} & EEG & 2 & 4.9 & 32 \\
ds007315~\cite{datasetOpenNeuroDs007315,htaDs007314Martzoukou2026} & EEG & 2 & 4.9 & 32 \\
ds007322~\cite{datasetOpenNeuroDs007322} & EEG & 22 & 18.5 & 64 \\
ds007338~\cite{datasetOpenNeuroDs007338,htaDs007338Kastrati2021} & EEG & 1 & 0.1 & 1 \\
ds007347~\cite{datasetOpenNeuroDs007347} & EEG & 3 & 1.8 & 22--23 \\
ds007353~\cite{datasetOpenNeuroDs007353} & EEG + MEG & 31 & 31.8 & 62--273 \\
ds007358~\cite{datasetOpenNeuroDs007358,htaDs007358Vianney2025} & EEG & 1,740 & 133.9 & 7--18 \\
ds007427~\cite{datasetOpenNeuroDs007427,htaDs007427HenaoIsaza2026} & EEG & 1 & 0.1 & 58 \\
ds007431~\cite{datasetOpenNeuroDs007431} & EEG & 5 & 17.1 & 64 \\
ds007454~\cite{datasetOpenNeuroDs007454} & EEG & 13 & 11.8 & 63 \\
ds007521~\cite{datasetOpenNeuroDs007521,htaDs007521Moerel2026} & EEG & 23 & 33.4 & 63 \\
ds007523~\cite{datasetOpenNeuroDs007523} & MEG + EEG--MEG & 58 & 93.3 & 306--366 \\
ds007524~\cite{datasetOpenNeuroDs007524} & MEG & 50 & 62.7 & 306 \\
ds007526~\cite{datasetOpenNeuroDs007526,htaDs007526Vered2026} & EEG & 144 & 19.3 & 60 \\
ds007537~\cite{datasetOpenNeuroDs007537} & EEG & 11 & 3.2 & 64 \\
ds007554~\cite{datasetOpenNeuroDs007554} & EEG & 30 & 13.8 & 32 \\
ds007558~\cite{datasetOpenNeuroDs007558} & EEG & 50 & 14.3 & 19 \\
ds007591~\cite{datasetOpenNeuroDs007591,htaDs007591Sato2026} & EEG & 3 & 2.0 & 128 \\
ds007615~\cite{datasetOpenNeuroDs007615,htaDs007615Normannseth2025} & EEG & 58 & 9.0 & 64 \\
ds007629~\cite{datasetOpenNeuroDs007629,htaDs007629Sun2026} & EEG & 1 & 0.4 & 63 \\
ds007640~\cite{datasetOpenNeuroDs007640} & MEG & 23 & 44.4 & 142 \\
ds007647~\cite{datasetOpenNeuroDs007647} & EEG & 21 & 8.1 & 32 \\
ds007648~\cite{datasetOpenNeuroDs007648,htaDs007648Brickwedde2026} & EEG & 12 & 9.4 & 63 \\
ds007655~\cite{datasetOpenNeuroDs007655} & EEG & 26 & 10.5 & 62 \\
ds007663~\cite{datasetOpenNeuroDs007663,htaDs007648Brickwedde2026} & MEG & 25 & 21.1 & 306 \\
ds007666~\cite{datasetOpenNeuroDs007666} & EEG & 42 & 12.7 & 19 \\
ds007667~\cite{datasetOpenNeuroDs007667} & EEG & 50 & 14.6 & 19 \\
ds007688~\cite{datasetOpenNeuroDs007688} & EEG & 31 & 11.1 & 64 \\
ds007808~\cite{datasetOpenNeuroDs007808,htaDs007808Inoue2026} & EEG & 3 & 482.5 & 75--128 \\
ds007823~\cite{datasetOpenNeuroDs007823} & EEG & 75 & 16.1 & 19 \\
ds007827~\cite{datasetOpenNeuroDs007827} & EEG & 38 & 16.9 & 64 \\
\midrule
\multicolumn{1}{@{}l}{\emph{OpenNeuro subtotal}} & \begin{tabular}[t]{@{}l@{}}EEG + MEG\\ + iEEG + EEG--MEG\end{tabular} & 17,995 & 11,766.2 & 1--428 \\
\midrule
TUH EEG~\cite{datasetTUH2016} & EEG & 14,527 & 23,248.1 & 17--22 \\
Cam-CAN~\cite{datasetCamCAN2017} & MEG & 648 & 221.5 & 306 \\
MEG UK & MEG + EEG--MEG & 321 & 217.4 & 264--338 \\
Private OPM-MEG & MEG & 84 & 51.0 & 26--122 \\
Kymata (English)~\cite{datasetKymata2026} & EEG--MEG & 21 & 20.2 & 370 \\
Kymata (Russian)~\cite{datasetKymata2026} & EEG--MEG & 15 & 7.5 & 362--371 \\
\midrule
\multicolumn{1}{@{}l}{\emph{Total}} & \begin{tabular}[t]{@{}l@{}}EEG + MEG\\ + iEEG + EEG--MEG\end{tabular} & 33,611 & 35,531.9 & 1--428 \\
\end{longtable}
\endgroup

\section{Model architecture}\label{sec:supp-architecture}
\begingroup
\tablebodyfont
\begin{longtable}{@{\extracolsep{\fill}}llcc@{}}
\caption{\textbf{Architecture configurations of BrainOmni2 and its tokenizer.}}\label{tab:model-architecture}\\
\toprule
Module & Configuration & Tokenizer & BrainOmni2\\
\midrule
\endfirsthead
\toprule
Module & Configuration & Tokenizer & BrainOmni2\\
\midrule
\endhead
\botrule
\endlastfoot
Temporal encoder & Kernel size & 36 & 36\\
 & Stride & 32 & 32\\
 & Output dimension & 512 & 512\\
\addlinespace
Sensor encoder & Spatial MLP & $6\rightarrow256\rightarrow512$ & $6\rightarrow256\rightarrow512$\\
 & Type embedding & $5\times512$ & $5\times512$\\
 & Output dimension & 512 & 512\\
\addlinespace
QSA encoder & Layers & 4 & 4\\
 & Latent queries & 32 & 32\\
 & Attention heads & 8 & 8\\
\addlinespace
Temporal attention & Layers & --- & 12\\
 & Attention heads & --- & 8\\
 & Position encoding & --- & Rotary\\
\addlinespace
Vector quantisation & Codebook dimension & 8 & ---\\
 & Codebook size & 4,096 & ---\\
 & Query-specific bias & $32\times512$ & ---\\
\addlinespace
QSA decoder & Layers & 4 & ---\\
 & Attention heads & 8 & ---\\
\addlinespace
Prediction head & Layer type & --- & RMSNorm + linear\\
 & Output dimension & --- & 4,096\\
\addlinespace
Transposed convolution & Kernel size & 36 & ---\\
 & Stride & 32 & ---\\
 & Output channels & 1 & ---\\
\end{longtable}
\endgroup

\section{Downstream datasets and preprocessing}\label{sec:supp-downstream-datasets}
We describe each dataset below by source, task, inputs, labels and, where relevant, preprocessing and partitions. Processed sample counts are listed in Supplementary Tables~\ref{tab:downstream-inputs} and~\ref{tab:auditory-inputs}.

BCI-IV-2a~\cite{datasetBCIIV2a2012} is a four-class motor imagery benchmark with EEG from nine participants. We retained the 22 EEG channels and extracted 4 s segments beginning 2 s after trial onset, labelled as left hand, right hand, both feet or tongue imagery.

PhysioNet-MI~\cite{datasetPhysioNet2000,datasetPhysioNetMI2009} contains 64-channel EEG from 109 participants performing cued actual and imagined movements. We used the motor imagery runs, excluded rest and extracted 4 s segments, labelled as left hand, right hand, both hands or both feet.

SHU-MI~\cite{datasetSHUMI2022} contains 32-channel EEG from 25 healthy participants during left and right hand grasping imagery. We used the supplied segmented trials as 4 s inputs.

FACED~\cite{datasetFACED2023} contains 32-channel EEG from 123 participants watching 28 emotion-eliciting clips. The released preprocessing low-pass filtered the data at 47 Hz, so we modified it to apply the 0.5--85 Hz bandpass filter and resampling to 256 Hz used for all datasets. We extracted nonoverlapping 10 s segments. Clip labels defined nine emotion categories: amusement, inspiration, joy, tenderness, anger, fear, disgust, sadness and neutral.

MAT~\cite{datasetMAT2019} contains EEG from 36 healthy participants at rest and during a serial subtraction task. We retained 20 channels and extracted nonoverlapping 5 s segments from eyes-closed rest and serial subtraction, labelled as rest or mental arithmetic.

MDD~\cite{datasetMDDPaper2017} supplied eyes-open and eyes-closed resting EEG from 33 participants with major depressive disorder and 30 healthy participants. We retained 20 channels and extracted nonoverlapping 5 s segments labelled by diagnosis.

ISRUC~\cite{datasetISRUC2016} contains expert-scored overnight polysomnography. We used the 100 recordings of subgroup I, retained six EEG channels and used 30 s epochs, labelled as wake, N1, N2, N3 or REM.

AD65~\cite{datasetAD65_2023} provided 19-channel eyes-closed resting EEG from 88 participants. We used the 36 participants with Alzheimer disease and 29 healthy participants, excluding the frontotemporal dementia group, and extracted nonoverlapping 10 s segments.

vEpiSet~\cite{datasetVEpiSet2025} contains clinical EEG from 84 participants annotated for interictal epileptiform discharges. We retained the 19 standard 10--20 channels and extracted 4 s event segments. We merged the five annotated discharge types into one discharge class and contrasted it with segments without discharges.

MEGBCI~\cite{datasetMEGBCI2021} is a motor and cognitive imagery dataset with 306-channel MEG from 17 healthy participants performing cued hand, feet, subtraction or word generation imagery. We extracted 3 s segments beginning 0.5 s after onset. MEGBCI-WS contrasted word generation with subtraction, MEGBCI-HF contrasted hand with foot imagery, and MEGBCI-HF-WS contrasted motor with cognitive imagery.

MMI~\cite{datasetMMI2022} contains MEG from the 51 publicly released adolescent participants, either healthy or with depression, during a monetary gambling task. We retained 269 sensors and used winning and losing feedback events. Epochs spanned $-0.25$ to 1 s relative to feedback, with baseline subtraction over the preceding 0.25 s.

OMEGA~\cite{datasetOMEGA2016} is an open archive of resting MEG acquired on CTF systems. We retained 256 sensors and extracted nonoverlapping 10 s segments. OMEGA-PD classified Parkinson disease and healthy controls in 347 participants older than 39.5 years, and OMEGA-sex classified female and male participants in 641 participants.

FNUSA~\cite{datasetFNUSAMayo2020} contains 3 s single-channel iEEG segments annotated by experts and recorded during awake rest in 14 participants with drug-resistant epilepsy. We excluded artefact and power line noise segments and classified the remaining segments from 12 participants as pathological or physiological activity. We applied a 50 Hz notch filter and a 0.5--85.3 Hz bandpass filter and resampled to 256 Hz.

MAYO~\cite{datasetFNUSAMayo2020} comes from a second centre of the same dataset, with nocturnal recordings in the 24 publicly released participants. After the same exclusion, we used segments from 15 participants. Labels and preprocessing matched FNUSA except for a 60 Hz notch filter.

Omni-iEEG~\cite{datasetOmniIEEG2026} harmonises presurgical ECoG and SEEG from 302 participants with epilepsy. We used two of its tasks: Omni-iEEG-ictal classified ictal and interictal activity in 25 participants, and Omni-iEEG-sleep classified sleep and wakefulness in 20 participants. We retained channels marked good and prepared single-channel 60 s inputs. Recordings in the original training split supplied up to five randomly placed segments, and those in the original test split supplied nonoverlapping segments. Downstream evaluation repartitioned participants into five cross-subject folds.

BrainTreebank~\cite{datasetBrainTreebank2024} contains intracranial recordings from 10 participants watching movies, with word-level annotations. We followed Population Transformer~\cite{methodPopulationTransformer2025} for subject, trial and electrode selection, sample construction and subject-dependent splits, retaining seven participants. Inputs comprised 5 s segments centred on selected events or words. The four binary tasks were speech detection, sentence onset, pitch and volume. Speech detection contrasted word-associated with nonspeech segments, sentence onset contrasted words at sentence onset with nonspeech controls, and pitch and volume contrasted the lower and upper quartiles of the aligned word features.

Somatomotor~\cite{datasetSomato2025} contains synchronous EEG--MEG recordings from five participants during right wrist median nerve stimulation followed by a left index finger response. We paired 306 MEG with 66 EEG channels and extracted 0.5 s segments spanning $-0.25$ to 0.25 s around stimulus or movement events.

Face~\cite{wakeman2015dataset} contains synchronous EEG--MEG recordings from the 18 publicly released healthy participants judging the symmetry of famous, unfamiliar and scrambled faces. We used the first presentation of each image and all 376 EEG and MEG channels, with epochs spanning $-0.2$ to 0.8 s after stimulus onset.

SINGSING~\cite{datasetOpenNeuroDs006629,inbar2025pitch} contains synchronous EEG--MEG recordings of pre-attentive pitch processing from the 19 publicly released adult participants during passive auditory oddball stimulation. We used 18 participants, excluding one whose files could not be read, with 241 MEG and 59 EEG channels and extracted epochs spanning $-0.1$ to 0.6 s around 195 Hz standards and 200, 215 or 235 Hz deviants. For each subject, we retained 360 standards and 120 trials from each deviant class.

VerbalWM~\cite{datasetVerbalWM2023,datasetVerbalWMBoran2020} examines verbal working memory with synchronous scalp EEG and iEEG from 15 participants with drug-resistant focal epilepsy. In a modified Sternberg task, subjects encoded, maintained and judged sets of four, six or eight consonants. We retained correct artefact-free trials with 48--101 combined EEG and iEEG channels. VerbalWM-load contrasted four- and eight-letter maintenance using 3 s segments spanning 2--5 s after trial onset. VerbalWM-stage classified encoding, maintenance and retrieval from the 1--3 s, 4--6 s and 6--8 s intervals, respectively. Subject-dependent splits divided the trials of each subject into 80\% training, 10\% validation and 10\% test sets, with all stage segments from a trial in the same partition.

LibriBrain~\cite{datasetLibriBrain2025} contains over 50 hours of 306-channel MEG from one participant listening to Sherlock Holmes audiobooks. Story groups Sherlock1--5, Sherlock6 and Sherlock7 formed the training, validation and test sets.

MEG-MASC~\cite{datasetMEGMASC2023} contains 208-channel MEG from 27 participants listening to four stories. Stories 2--3, story 0 and story 1 formed the training, validation and test sets.

Armeni~\cite{datasetArmeni2022} contains MEG from three participants listening to audiobooks over ten sessions. We retained 269 channels. Sessions 1--8, 9 and 10 formed the training, validation and test sets.

Broderick~\cite{datasetBroderick2018} contains 128-channel EEG from 19 participants listening to an audiobook. Runs 1--16, 17--18 and 19--20 formed the training, validation and test sets.

SpanishBCBL~\cite{datasetSpanishBCBL2026} contains MEG recorded while participants typed briefly memorised sentences. We used 306-channel MEG from the 19 participants of the Brain2Qwerty v1 MEG cohort. We excluded practice trials and sentences without valid keystrokes and partitioned the retained sentences into 4,144 training, 562 validation and 440 test samples. For BrainOmni2, the MEG was resampled to 256 Hz, filtered with a 0.5--85 Hz bandpass filter and 50 and 60 Hz notch filters, and standardised within each sentence. Checkpoints were selected by the lowest validation CER.

\begin{table}[!htbp]
\caption{\textbf{Processed downstream inputs for unimodal and multimodal sequence-level decoding.}}\label{tab:downstream-inputs}
\begin{tabular*}{\textwidth}{@{\extracolsep{\fill}}llrrrrr@{}}
\toprule
Task & Modality & Participants & Channels & Classes & Duration (s) & Samples\\
\midrule
\multicolumn{7}{@{}l}{\emph{Unimodal tasks}}\\
BCI-IV-2a & EEG & 9 & 22 & 4 & 4 & 5,184\\
PhysioNet-MI & EEG & 109 & 64 & 4 & 4 & 9,837\\
SHU-MI & EEG & 25 & 32 & 2 & 4 & 11,988\\
FACED & EEG & 123 & 32 & 9 & 10 & 10,332\\
MAT & EEG & 36 & 20 & 2 & 5 & 1,707\\
ISRUC & EEG & 100 & 6 & 5 & 30 & 89,240\\
MDD & EEG & 63 & 20 & 2 & 5 & 7,143\\
AD65 & EEG & 65 & 19 & 2 & 10 & 10,641\\
vEpiSet & EEG & 84 & 19 & 2 & 4 & 25,449\\
MEGBCI-WS & MEG & 17 & 306 & 2 & 3 & 3,400\\
MEGBCI-HF & MEG & 17 & 306 & 2 & 3 & 3,400\\
MEGBCI-HF-WS & MEG & 17 & 306 & 2 & 3 & 6,800\\
MMI & MEG & 51 & 269 & 2 & 1.25 & 3,057\\
OMEGA-PD & MEG & 347 & 256 & 2 & 10 & 32,261\\
OMEGA-sex & MEG & 641 & 256 & 2 & 10 & 18,093\\
FNUSA & iEEG & 12 & 1 & 2 & 3 & 147,030\\
MAYO & iEEG & 15 & 1 & 2 & 3 & 71,957\\
Omni-iEEG-ictal & iEEG & 25 & 1 & 2 & 60 & 51,669\\
Omni-iEEG-sleep & iEEG & 20 & 1 & 2 & 60 & 11,645\\
BrainTreebank & & & & & & \\
\quad sentence onset & iEEG & 7 & 91--205 & 2 & 5 & 19,566\\
\quad speech detection & iEEG & 7 & 91--205 & 2 & 5 & 50,674\\
\quad pitch & iEEG & 7 & 91--205 & 2 & 5 & 27,011\\
\quad volume & iEEG & 7 & 91--205 & 2 & 5 & 27,011\\
\addlinespace
\multicolumn{7}{@{}l}{\emph{Multimodal tasks}}\\
Somatomotor & EEG--MEG & 5 & 372 & 2 & 0.5 & 1,208\\
Face & EEG--MEG & 18 & 376 & 3 & 1 & 8,100\\
SINGSING & EEG--MEG & 18 & 300 & 4 & 0.7 & 12,960\\
VerbalWM-load & EEG--iEEG & 15 & 48--101 & 2 & 3 & 1,972\\
VerbalWM-stage & EEG--iEEG & 15 & 48--101 & 3 & 2 & 8,439\\
\botrule
\end{tabular*}
\end{table}

\begin{table}[!htbp]
\caption{\textbf{Processed inputs for auditory decoding.}}\label{tab:auditory-inputs}
\begin{tabular}{@{}llrrrrr@{}}
\toprule
Dataset & Modality & Participants & Channels & Classes & Duration (s) & Samples\\
\midrule
LibriBrain & MEG & 1 & 306 & 3 & 10 & 18,653\\
MEG-MASC & MEG & 27 & 208 & 3 & 10 & 17,738\\
Armeni & MEG & 3 & 269 & 3 & 10 & 9,105\\
Broderick & EEG & 19 & 128 & 3 & 10 & 6,726\\
\botrule
\end{tabular}
\footnotetext{Each output frame is labelled as vowel, consonant or silence.}
\end{table}

\section{Baseline model details}\label{sec:supp-baselines}

Models with released code and checkpoints used their required preprocessing. We followed the original classifier architectures of the baseline models where possible.

REVE~\cite{baselineREVE2025} is an EEG foundation model pretrained on more than 60,000 hours of EEG from 24,274 subjects. Each channel is divided into overlapping temporal patches, which are linearly embedded. A 4D positional encoding combines Fourier features of the 3D electrode coordinates and the patch index with a learnable linear projection, so that the model accommodates arbitrary signal lengths and electrode arrangements without a fixed montage. Pretraining follows a masked autoencoder, in which spatiotemporal block masking hides contiguous regions across neighbouring electrodes and time, and the raw EEG of the masked patches is reconstructed. Full finetuning retained the native classifiers of the released REVE code, which use different task head architectures for different tasks. For frozen-backbone probing, to allow a fair comparison with the other baselines, we averaged the REVE output features over time and passed them through RMSNorm and a linear layer.

MEG-XL~\cite{baselineMEGXL2026} is an MEG foundation model pretrained by masked token prediction on 2.5 min MEG samples for data-efficient word decoding. A frozen neural tokenizer converts each channel into discrete tokens, which a criss-cross Transformer processes together with sensor embeddings. We averaged the output features over time, concatenated them across sensors and passed them to a two-layer MLP. Finetuning updated the backbone and task head, and the tokenizer remained frozen.

BrainOmni~\cite{baselineBrainOmni2025} is an EEG and MEG foundation model that combines signal features with sensor metadata. For unimodal sequence-level decoding, we averaged the backbone features over time and flattened the resulting features before passing them to a two-layer MLP. During finetuning, we skipped the codebook of BrainOmni and passed continuous tokenizer outputs to the subsequent network. We finetuned the braintokenizer together with the transformer.

Brant~\cite{baselineBrant2023} is an iEEG foundation model pretrained to capture long-term temporal dependencies and spatial correlations in the time and frequency domains. We applied it jointly to all input channels, averaged the resulting features over time and channels, and passed them to a three-layer MLP.

BrainBERT~\cite{baselineBrainBERT2023} is a channel-wise iEEG Transformer pretrained by masking super-resolution spectrograms. We applied it to each channel independently, averaged features over time and channels, and passed them to a linear head.

CTNet~\cite{baselineCTNet2024} combines convolutional feature extraction with Transformer-based global modelling and was developed for EEG motor imagery. We evaluated it on unimodal sequence-level decoding across the three modalities and on auditory decoding, with task-specific sequence or frame outputs.

EEGNet~\cite{baselineEEGNet2018} is a compact convolutional model for EEG-based brain--computer interfaces. We evaluated it on unimodal sequence-level decoding across the three modalities and on auditory decoding, with task-specific sequence or frame outputs.

BBL~\cite{baselineBBL2025} is an MEG model pretrained with neuroscience-informed self-supervision for speech decoding. We used its released checkpoint for auditory decoding on LibriBrain, MEG-MASC and Armeni, classifying features at each frame with subject embeddings and updating the backbone, embeddings and head during finetuning.

Encoder Async is the Brain2Qwerty v2 CTC encoder~\cite{baselineBrain2QwertyV2_2026}, which decodes character sequences without known keystroke onsets. We trained it on SpanishBCBL with and without subject embeddings. The comparison used only the encoder, excluding the word-level aligner and language model of the full Brain2Qwerty v2 system.

\section{Cortical associations of latent queries}
\label{sec:supp-cortical-associations}

\textbf{Inputs to the group template.} The group template gave equal weight to five dataset maps. For Kymata, Somatomotor and Face, the EEG and MEG maps were computed separately from the same recordings and averaged with equal weight. Armeni contributed an MEG map and VerbalWM a scalp EEG map. The first four datasets used nonoverlapping 10 s windows at 256 Hz, whereas VerbalWM contributed maintenance-phase recordings (Supplementary Table~\ref{tab:cortical-association-inputs}). For Kymata, Somatomotor, Armeni and Face, individual MRI surfaces and three-layer boundary-element models supplied minimum-norm inverses, using shrinkage covariance, orientation looseness 0.2, no depth weighting and $\lambda^2=1/16$. Covariance used pre-stimulus background for Kymata and recording data otherwise. Sensor columns of the cortical-normal inverse were aligned with the attention channels.

For Kymata, Somatomotor and Face, each modality had its own inverse operator. The same pretrained BrainOmni2 model was used across datasets.

\begin{table}[!htbp]
\caption{\textbf{Inputs to the group cortical template.}}\label{tab:cortical-association-inputs}
\begin{tabular}{@{}llrrr@{}}
\toprule
Dataset & Input & Identifiers & Recordings & Windows\\
\midrule
Kymata & EEG and MEG & 21 & 81 & 6,479\\
Somatomotor & EEG and MEG & 5 & 15 & 400\\
Armeni & MEG & 3 & 30 & 12,723 \\
Face & EEG and MEG & 16 & 96 & 4,710 \\
VerbalWM & EEG & 15 & 68 & 2,903\\
\botrule
\end{tabular}
\footnotetext{Each dataset contributes one noninvasive association matrix. Counts refer to registered localisation identifiers, recordings and windows. Simultaneous EEG and MEG recordings and their windows are counted once.}
\end{table}

\textbf{Synchronous EEG and iEEG inputs.} VerbalWM used paired scalp EEG and iEEG windows from the maintenance phase for the cortical association analysis~\cite{datasetVerbalWM2023,datasetVerbalWMBoran2020}. Standard 10--20 EEG positions and published MNI iEEG coordinates were mapped to fsaverage. The fsaverage anatomy supplied physical geometry, and sensor positions were centred and scaled for model input. Attention was aggregated by the same rollout over QSA encoder blocks as for the other datasets.

EEG forward models used MNE, and iEEG forward models used OpenMEEG internal potentials with a three-layer conductor~\cite{gramfort2013mne,gramfort2010openmeeg}. Contacts outside the brain and cortical sources within 2 mm of retained contacts were excluded. With referenced gain $L_{\rm ref}$, reference transform $D$, covariance whitening $H$ and rank $r_C$, $F=HL_{\rm ref}/a$, $a^2=\|HL_{\rm ref}\|_F^2/r_C$ and $\mathcal K=F^\top(FF^\top+\lambda^2I)^{-1}HD/a$, with $\lambda^2=1/16$. Estimates from the fsaverage anatomy, rather than individual anatomy, extrapolate beyond implanted regions.

VerbalWM attention was averaged within recordings before ROI projection, then across recordings within subjects and across subjects equally.

\textbf{Initialisation comparison.} Three randomly initialised models were analysed with the same inputs and inverse operators as the pretrained model, with each parameter state held fixed across recordings. Within each dataset--modality condition, architecture, inputs, standardisation, inverse operators, rollout and ROI projection matched the pretrained analysis. Correlation matrices and reproducibility summaries retain each initialisation separately.

\textbf{Task heads and query removal.} SINGSING, Face and BCI-IV-2a task heads were trained with three seeds in each of five folds. VerbalWM used one trained iEEG task head for the stage task (Supplementary Section~\ref{sec:supp-downstream-datasets}). For stage decoding, maintenance epochs spanned 4--6 s after trial onset. The iEEG association matrix used maintenance recordings, including four-, six- and eight-letter trials. Query removal results are shown in Supplementary Table~\ref{tab:query-removal}.

\begin{table}[!htbp]
\caption{\textbf{Query removal with fixed task heads.}}\label{tab:query-removal}
\begin{tabular}{@{}llrrrrr@{}}
\toprule
 & & & & \multicolumn{3}{c@{}}{Loss after removing 16 queries}\\
\cmidrule(l){5-7}
Task & Modality & Classes & Baseline & High weight & Random & Low weight\\
\midrule
SINGSING & EEG--MEG & 4 & 0.4491 & 0.1495 & 0.0150 & $-0.0332$\\
Face & EEG--MEG & 3 & 0.7344 & 0.1024 & 0.0540 & \phantom{$-$}0.0319\\
BCI-IV-2a & EEG & 4 & 0.6260 & 0.1462 & 0.1071 & \phantom{$-$}0.0771\\
\botrule
\end{tabular}
\footnotetext{Baselines and paired losses are mean balanced accuracies averaged over seeds within folds and then over five folds. Loss is baseline minus performance after removal of 16 queries. Negative loss denotes improved performance.}
\end{table}

\bibliography{sn-bibliography}